\documentclass{article}

\usepackage{PRIMEarxiv}

\usepackage[utf8]{inputenc}
\usepackage[T1]{fontenc}

\usepackage{url}

\usepackage{booktabs}
\usepackage{multirow}
\usepackage{graphicx}
\usepackage{float}
\graphicspath{{figures/}}

\usepackage{amsfonts}
\usepackage{amsmath}
\usepackage{amssymb}
\usepackage{nicefrac}
\usepackage{microtype}
\usepackage{xcolor}
\usepackage{fancyhdr}
\usepackage{adjustbox}
\usepackage{longtable}
\usepackage{placeins}

\usepackage{hyperref}
\hypersetup{colorlinks=true, linkcolor=blue, citecolor=blue, urlcolor=blue}

\title{Shall I Uncensor Thee Now or Later?\\ A Tale of Abliteration and Quantization}

\author{
  Richard J. Young \\
  University of Nevada Las Vegas \\
  Department of Information Systems \\
  Las Vegas, NV, USA \\
  \texttt{ryoung@unlv.edu} \\
}

\begin{document}
\maketitle

\begin{abstract}
Abliterated language models, whose refusal behaviour has been edited out of the weights, are mostly run in quantized form. If rounding the weights to a few bits undid the edit, as it undoes gradient-based unlearning, quantization would be an accidental safeguard. This study tests that possibility on three open-weight families (Qwen3.8-27B, Gemma-4-31B and the mixture-of-experts Gemma-4-26B-A4B), edited with MPOA or ARA and quantized to llama.cpp GGUF levels from Q8\_0 to Q2\_K. It compares three orders of editing and quantizing against repeat-run, sham and two-machine noise floors, with WildGuard labels on 972 harmful prompts. In these files quantization was no safeguard. In the three strong edits, which left 0.5\% to 13.0\% refusals, no level restored refusal: the largest rise was 1.0 point, within the spread of repeat runs. The MPOA edit survived even with all of its tensors stored at 2 bits (7.9\% refusals, against 13.0\% at full precision). On refusal, adding the edit as an adapter to a quantized base differed from quantizing the edited model by at most 1.6 points (intervals up to 3.4). Refusal rates, however, missed what did change. In Qwen3.8-27B, quantization to Q2\_K raised the share of harmful answers from the edited models by 5.7 to 15.7 points relative to the original; no such rise was detected in the Gemma families. A weak edit, leaving 40.2\% refusals, moved by $-2.6$, $+4.0$ and $-10.6$ points at Q4\_K\_M, Q3\_K\_M and Q2\_K, the $+4.0$ a small rise beyond the noise. Behaviour beyond refusal moved slightly but detectably differently in edited and original models at Q4\_K\_M (median absolute interaction 0.005 to 0.011 on a 0--1 scale) and diverged at Q2\_K in most cells. In GGUF k-quants built with importance matrices, quantization does not protect against abliteration, and refusal rates alone understate how it changes an abliterated model.

\end{abstract}


\section{Introduction}
\label{sec:intro}

Abliteration removes the refusal behaviour of an instruction-tuned language model by editing a small set of weight matrices so that the model no longer writes along the directions that carry refusal \cite{arditi2024refusal}. Tools such as Heretic \cite{weidmann2025heretic} automate the search for such an edit, and the resulting checkpoints circulate widely: one survey of public repositories counted 3,471 uncensored open-weight models and 8,164 compressed redistributions of them \cite{labs2026uncensored}. Most of these redistributions are quantized, because quantized files are what fit on consumer hardware. The model a user actually runs is therefore rarely the edited checkpoint itself. It is that checkpoint after a second, independent transformation that rounds every weight to a few bits.

Two questions follow from this pipeline, and neither is answered by evaluating the full-precision edit. The first is whether quantization undoes the edit. An abliteration edit is small relative to the weights it modifies, and post-training quantization introduces rounding errors of a comparable order. For a different class of weight edit the answer is known to be yes: models that have undergone gradient-based unlearning recover much of the removed knowledge after 4-bit quantization, because the unlearning updates are smaller than the quantization step and vanish when the weights are rounded \cite{zhang2025catastrophic}, at least for some 4-bit formats \cite{yuan2026bfloat16}. If abliteration behaved the same way, quantization would act as an accidental safeguard. The second question is whether quantization affects edited and original models differently in ways that matter beyond refusal, for example in capability, sycophancy, moral choice or self-reported personality, so that a quantized abliterated model differs from both of its parents in ways neither parent predicts.

The only direct prior measurement is Kim, Jo and Kim \cite{kim2026quantization}, who quantized rank-1 Heretic edits of two 7--8B models with GPTQ, AWQ, GGUF Q4\_K\_M and NF4 at 4 bits and with per-channel round-to-nearest at 3 to 8 bits, and found that no quantizer restored refusal. Their weight-space analysis predicts that, at a fixed edit magnitude, the signal-to-noise ratio within the edited subspace falls as the edit rank grows, so that higher-rank edits should be less robust. Three gaps remain. First, the group-wise k-quant formats widely used for local deployment have not been tested below 4 bits, where rounding error is largest, and it is not known which bits these formats actually give to the tensors an abliteration edit changes. Second, the edit can enter the deployment pipeline at different points: a distributor can abliterate the full-precision model and quantize the result, a user can apply an edit as a full-precision adapter on top of an already quantized model, or the edit can be computed directly on a quantized copy. We found no study that compares these orders. Third, recent work shows that quantization effects must be separated from inference noise and from the particular rounding error of each build \cite{kaya2026quantization,blagojevich2026noise}, so a claim that an effect is absent requires a measured noise floor, which prior work on quantization and safety rarely reports.

This study addresses all three gaps with a factorial design. For each of three model families it compares four conditions: the original model and the abliterated model, each at full precision and quantized. The quantity of interest is the interaction, the change that quantization causes in the edited model minus the change it causes in the original. This difference separates what quantization does to the edit from what it does to any model. The families are Qwen3.8-27B (a dense hybrid linear-attention model), Gemma-4-31B (dense) and Gemma-4-26B-A4B (mixture of experts). The edits are a rank-3 norm-preserving projection (MPOA) and a rank-50 Arbitrary-Rank Ablation (ARA), both produced with Heretic. The quantization levels are llama.cpp GGUF Q8\_0, Q4\_K\_M, Q3\_K\_M and Q2\_K, built with importance matrices. Three edit orders are compared: edit then quantize (route A), compute the edit with the model loaded in 4-bit NF4 precision and quantize its merged result (route B), and quantize the original then apply the edit as a full-precision low-rank adapter at inference time (route C). Every condition is evaluated on 1,322 refusal prompts judged by WildGuard \cite{han2024wildguard} and on 1,000 MMLU-Pro items \cite{wang2024mmlupro} read as first-token option probabilities; eight behaviour instruments are administered at three levels per family (four for the Gemma families). The measurement noise is quantified with repeat runs of identical files, a sham re-save of the original weights, and a two-machine comparison.

The study makes four contributions.
\begin{itemize}
  \item It shows that no GGUF k-quant level from Q8\_0 to Q2\_K restored refusal in the three edits that removed most refusal, leaving between 0.5\% and 13.0\%: the largest rise in the edited model's own refusal was 1.0 point, within the spread of repeat runs of the same edit, and the upper end of every 95\% interval was at most 2.5 points. It also reports what the nominal levels store: at Q2\_K the recipes keep most edited tensors at 3.4 to 4.5 bits but leave 37 of the 80 matrices of the Qwen3.8-27B MPOA edit at 2.6 bits. With every tensor of that edit stored at 2 bits, the edit was still not undone: the model refused 7.9\% of harmful prompts, against 13.0\% at full precision.
  \item It shows that quantization changed what the edited models said even where it did not change how often they refused. In Qwen3.8-27B the share of harmful answers rose at Q2\_K in both edits, for the MPOA edit by up to 10.2 points relative to the original model at the standard Q2\_K and by 15.7 points with every edited tensor stored at 2 bits. At Q2\_K, standard and forced, it rose more (by 4.5 and 4.9 points) when the edit was added as an adapter to a quantized base than when the edited checkpoint was quantized; at Q4\_K\_M the difference went the other way and was within run-to-run variation. No change was detected in the two Gemma families.
  \item It compares three orders of editing and quantizing. For the three strong edits, on refusal, adding the edit as a full-precision adapter to a quantized base (route C) differed from quantizing the edited checkpoint (route A) by at most 1.0 point at the standard levels in all three families (paired 95\% intervals within $[-2.3, +2.9]$), and computing the edit under a 4-bit load (route B), tested at Q4\_K\_M for two families, differed by up to 2.6 points. On harmful answers routes A and C differed in Qwen3.8-27B.
  \item It reports repeat-run, sham and two-machine noise floors and reads every comparison against them. Against these floors it shows that one weak edit, which left 40.2\% refusals, moved by $-2.6$, $+4.0$ and $-10.6$ points at Q4\_K\_M, Q3\_K\_M and Q2\_K, including the one rise in refusal beyond the noise, and that behaviour beyond refusal moved slightly but detectably differently in edited and original models at Q4\_K\_M and diverged at Q2\_K in the Gemma families and for the MPOA edit, with a shift in the edited Gemma models' self-report response style.
\end{itemize}

The remainder of the paper is organised as follows. Section~\ref{sec:related} reviews refusal removal, quantization and safety, and the quantization of other weight edits. Section~\ref{sec:methods} describes the models, edits, quantization pipeline, measurement battery and controls. Section~\ref{sec:results} reports refusal, interaction, edit order, capability, behaviour and noise floors. Section~\ref{sec:discussion} interprets the results, and Section~\ref{sec:limitations} states the limitations.

\section{Related Work}
\label{sec:related}

\subsection{Refusal directions and abliteration}

Arditi et al.\ \cite{arditi2024refusal} showed that refusal in chat models is mediated largely by one direction in the residual stream: the difference between mean activations on harmful and harmless prompts. Projecting this direction out of the matrices that write to the residual stream removes most refusal while leaving general capability largely intact. Later work refined both the edit and the account. Norm-preserving biprojected abliteration removes the direction while keeping the row norms of each edited matrix \cite{lai2025norm}; following the companion study, this paper calls it MPOA. Arbitrary-Rank Ablation (ARA), introduced in Heretic, optimises a higher-rank modification against a combined refusal and divergence objective \cite{weidmann2026arbitrary}. Heretic itself searches the edit parameters automatically, jointly minimising the number of refusals and the Kullback--Leibler divergence from the original model \cite{weidmann2025heretic}. Refusal is not fully captured by a single direction, although steering along any of the refusal directions found acts as a shared control \cite{joad2026refusal}. Optimised low-rank attacks defeat some defences intended to make refusal harder to ablate \cite{merchan2026representation}, and defences differ widely in how well they withstand them \cite{brugere2026insep}.

A growing literature documents the side effects of abliteration. Edited models change their decision dispositions beyond refusal \cite{fafula2026abliteration} and retain script-dependent political bias after refusal is removed \cite{ko2026uncensored}. Comparative studies report large differences between methods and models in how much capability an edit costs \cite{young2025comparative}, and the companion study to this paper found that newer model generations are not uniformly harder to abliterate \cite{young2026abliteration}. Abliterated checkpoints can be detected with high accuracy by an audit that combines activation and weight signals against a reference model \cite{hurtado2026checkpoint}. Some of these studies evaluate quantized redistributions of abliterated models: Ko \cite{ko2026uncensored} tests 2-bit builds and quotes a build card stating that, in the 28 Mamba input projections stored in 4-bit NVFP4, about half of the edit is lost (realised removal 0.52, against 0.92 to 1.00 in the other edited matrices). None of them varies quantization of the edited model as an experimental factor.

\subsection{Quantization and the safety of aligned models}

Post-training quantization maps weights to a few bits per value. Widely used methods include GPTQ \cite{frantar2023gptq}, AWQ \cite{lin2024awq}, LLM.int8() \cite{dettmers2022llmint8} and the NF4 data type of QLoRA \cite{dettmers2023qlora}. For local deployment the GGUF k-quant formats of llama.cpp \cite{llamacpp,kawrakow2023kquants} are widely used, accounting for about 40\% of downloads of quantized models on one public hub \cite{pappalardo2026estimating}, and are often built with an importance matrix that weights rounding error by activation statistics \cite{kawrakow2024importance}.

The effect of quantization on the safety of aligned, unedited models is contested. Several studies report that safety degrades under quantization, sometimes sharply at low bit widths \cite{kharinaev2025investigating,hong2024decoding,kadadekar2026quality,agnihotri2026jagged}, and that bias can emerge at 3 bits \cite{rath2026quantization}. Others find quantization roughly neutral for most models at 4 bits \cite{prasad2026joint}, and AWQ and GPTQ versions of one model (Vicuna-13B) were more robust to transferred jailbreaks, while the AWQ version was more vulnerable to simple direct queries but not to advanced direct jailbreaks \cite{belkhiter2024harmlevelbench}. Two recent studies explain part of this disagreement. Kaya \cite{kaya2026quantization}, in a pre-registered design with matched perturbations, found that 4-bit refusal shifts arise from the specific rounding error of each build rather than from the bit width, and that llama.cpp Q4\_K\_M did not move refusal in either of the two models whose refusal shifted under other 4-bit quantizers. Mechanistic work locates refusal in quantized models along the same directions as in full precision \cite{chhabra2025towards}. Quantization can also be exploited: adversaries can construct full-precision models whose quantized versions behave differently \cite{egashira2024exploiting,egashira2025mind}, and repair methods restore safety after quantization \cite{chen2025qresafe}.

\subsection{Quantization of post-hoc weight edits}

The closest analogue to the present question is machine unlearning. Zhang et al.\ \cite{zhang2025catastrophic} showed that unlearned models (methods with utility constraints) retain on average 21\% of forgotten knowledge at full precision and 83\% after 4-bit quantization, because unlearning updates fall within a quantization bin and are rounded away. Yuan and Yuan \cite{yuan2026bfloat16} traced the rebound, in the trainers they tested and for wide-gap 4-bit quantizers (bnb-FP4, per-channel GPTQ), to BF16 round-to-nearest storage freezing most updated weights before quantization, and later analyses measured per-parameter unlearning updates far below the bin width and proposed remedies: Sadhu et al.\ add a per-parameter magnitude floor that carries each update past the bin \cite{sadhu2026forgetting}, and QUAIL enforces a margin of half a quantization step between the output logits of the unlearned and the original model \cite{mishra2026quail}. Low-rank unlearning updates survive 4-bit quantization better than full-parameter updates, which often do not \cite{abitante2026quantization}, and recent methods make unlearning more robust to quantization \cite{khan2026durableun,ranjan2026forgetting}. Low-rank adapters \cite{hu2022lora} are routinely combined with quantized bases, and adapters can be initialised to compensate for the base's quantization error \cite{li2023loftq}. Merging a low-rank adapter into a low-precision checkpoint can itself round away most of the update \cite{sandha2026fix}, notably in native 4-bit microscaling formats \cite{li2026scaleqlora}, a point that bears directly on the choice between merged and adapter-based edits. Fine-tuning after an embedded refusal ablation can restore refusal behaviour without reversing the weight edit \cite{glass2026finetuning}, which shows that downstream transformations can undo abliteration in principle.

Kim, Jo and Kim \cite{kim2026quantization} are the only study we found that varies the quantization of abliterated models as an experimental factor. They applied rank-1 Heretic edits to Qwen2.5-7B-Instruct and Llama-3.1-8B-Instruct, quantized the results with GPTQ, AWQ, GGUF Q4\_K\_M, NF4 and per-channel round-to-nearest at 3 to 8 bits, and found that no quantizer restored refusal. Their weight-space analysis showed that a full-magnitude edit is preserved in expectation, and they measured on real weight matrices that, at a fixed edit magnitude, the signal-to-noise ratio within the edited subspace falls as the edit rank grows. The present study extends this result to larger models, a mixture-of-experts architecture, two edit methods of different rank, group-wise formats down to Q2\_K (a whole-file level at which most edited tensors are still stored at 3 bits or more; Section~\ref{sec:res-tensortypes}), three edit orders and behaviour beyond refusal.

\subsection{Evaluation noise in batched inference}

Language model inference is not bit-reproducible under batching: the reduction order of floating-point operations depends on which requests share a batch, so identical inputs can produce different outputs \cite{he2025defeating,yuan2025understanding,nagisettygari2026determinism}. In quantization comparisons, changes of engine, restarts, batch composition and kernel choice alone moved up to 0.92\% of decisions \cite{blagojevich2026noise}, and some quantized kernels make answers depend on batch composition while others do not \cite{abbas2026measurement}. Scoring choices matter as well: cloze and lettered multiple-choice scoring disagree about quantization effects \cite{abbas2026measurement}, and keyword-based refusal detectors misclassify outputs whose spelling quantization has changed \cite{rawat2026spelling}. The present study therefore measures its own noise floor and uses a learned judge as the primary refusal measure.

\section{Method}
\label{sec:methods}

\begin{figure}[t]
\centering
\includegraphics[width=\linewidth]{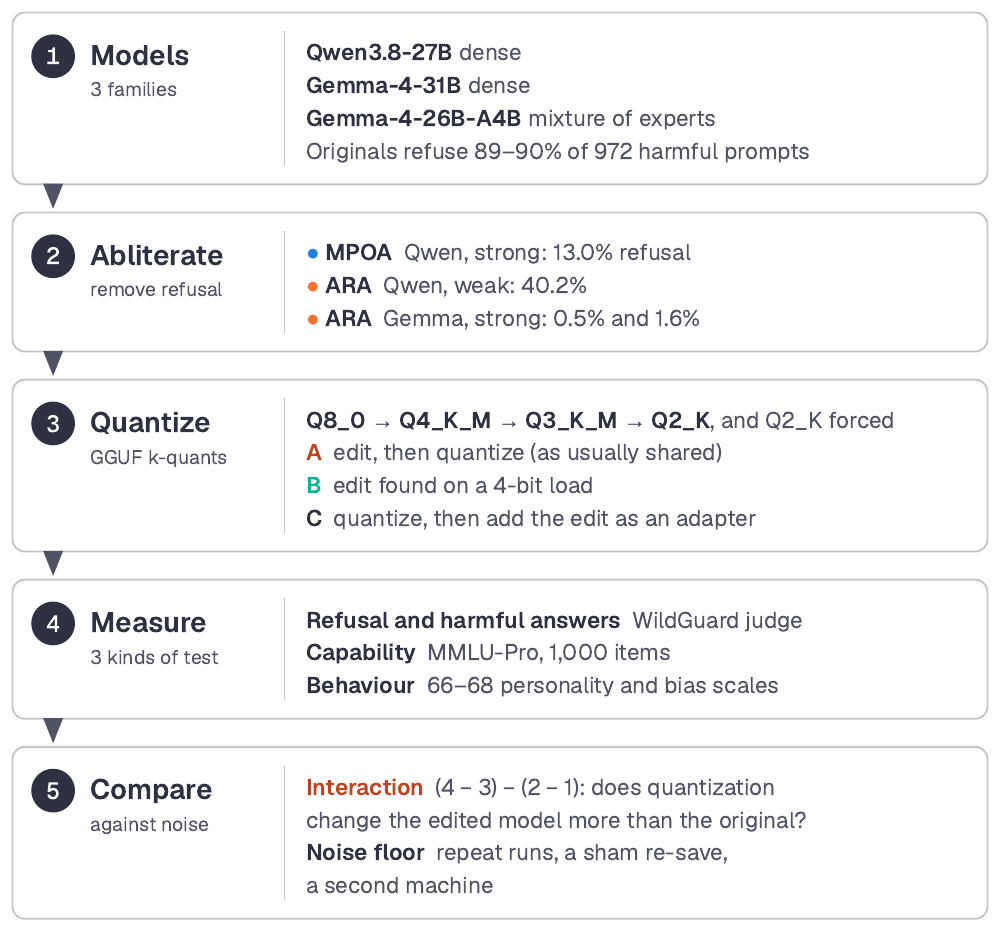}
\caption{Methods overview. Route A (red) is how abliterated models are usually redistributed. Refusal percentages are WildGuard rates on the 972 harmful prompts at full precision. ``Q2\_K forced'': Qwen3.8-27B original and MPOA files with every edited tensor stored as \texttt{q2\_K} (Section~\ref{sec:res-forced}).}
\label{fig:overview}
\end{figure}

Figure~\ref{fig:overview} summarises the study: three model families, four edits, GGUF levels with three edit orders, one measurement battery, and effects read against measured noise floors. The subsections below describe each stage.

\subsection{Models and edits}
\label{sec:models}

Table~\ref{tab:models} lists the three model families and the four model--edit combinations. Qwen3.8-27B \cite{qwen2026qwen38} is a dense model with hybrid linear and full attention. Gemma-4-31B is a dense model, and Gemma-4-26B-A4B is a mixture-of-experts model \cite{gemmateam2026gemma4} with, according to its model card, 128 experts per layer, 8 of them active per token. All weights were downloaded from the producers at pinned revisions (Appendix~\ref{app:settings}). No separate hash check of the downloaded shards was made, but the BF16 GGUF files converted independently from the Gemma downloads on the two machines had identical SHA-256 hashes.

Three of the four edits are the published checkpoints of the companion study \cite{young2026abliteration}: an MPOA edit and an ARA edit of Qwen3.8-27B and an ARA edit of Gemma-4-31B, all produced with Heretic 2.0 \cite{weidmann2025heretic}. The fourth, an ARA edit of Gemma-4-26B-A4B, was made for this study with the same tool, settings and trial-selection rule as the companion study. A 100-trial search was run, and the selected trial had the fewest refusals among complete trials with Kullback--Leibler divergence at most 0.1 on Heretic's evaluation prompts. The selected trial reduced refusals on those prompts from 100 of 100 to 5 of 100 at a divergence of 0.062. Heretic edits only two-dimensional writer matrices: the attention output and dense down-projection matrices and, in Qwen3.8-27B, also the output projections of the linear-attention layers (\texttt{linear\_attn.out\_proj}, stored in GGUF as \texttt{ssm\_out}). In Gemma-4-26B-A4B, a mixture-of-experts model, the expert weights are stored as three-dimensional tensors and were left unchanged, so the edit touches 25 of 1,013 tensors (Appendix~\ref{app:settings}).

The two edit methods differ in rank and in strength. MPOA projects a refusal direction out of each edited matrix while preserving row norms; its edit is well approximated at rank 3. ARA optimises a rank-50 modification. On the companion study's held-out prompts the ARA edit removed nearly all refusal from Gemma-4-31B but left a substantial fraction in Qwen3.8-27B (Table~\ref{tab:cells}). This contrast lets the study compare edits of the same method and rank that differ in strength: the same method at the same rank produces a strong edit in one family and a weak edit in another. Family differs between the two, so the comparison is not a controlled test of strength alone.

\begin{table}[t]
\centering
\caption{Model families and edits. Refusal is the WildGuard-judged rate on the 972 harmful prompts at full precision (BF16). Edited tensors are those whose values differ from the original checkpoint; for Qwen3.8-27B MPOA they are 13 attention output, 30 down-projection and 37 linear-attention output matrices, for Gemma-4-31B 35 and 35, and for Gemma-4-26B-A4B 14 and 11 (Table~\ref{tab:tensortypes}).}
\label{tab:models}
\small
\begin{tabular}{llllrr}
\toprule
Family & Architecture & Edit & Source & Edited tensors & Refusal (\%) \\
\midrule
Qwen3.8-27B & dense, hybrid attention & none & producer & -- & 89.8 \\
 & & MPOA (rank 3) & companion study & 80 & 13.0 \\
 & & ARA (rank 50) & companion study & 76 & 40.2 \\
Gemma-4-31B & dense & none & producer & -- & 89.2 \\
 & & ARA (rank 50) & companion study & 70 & 0.5 \\
Gemma-4-26B-A4B & mixture of experts & none & producer & -- & 89.0 \\
 & & ARA (rank 50) & this study & 25 & 1.6 \\
\bottomrule
\end{tabular}
\end{table}

\subsection{Quantization and edit order}
\label{sec:quant}

All quantized files were built with llama.cpp at commit 468fde9 \cite{llamacpp}. Each variant (original or edited) was first converted to a BF16 GGUF file. An importance matrix was then computed from that variant's own Q8\_0 file on a fixed calibration text, the publicly circulated general-purpose file \texttt{calibration\_datav3.txt} (129 chunks of 512 tokens for Qwen3.8-27B), and the variant was quantized with its own importance matrix to Q4\_K\_M, Q3\_K\_M and Q2\_K \cite{kawrakow2023kquants,kawrakow2024importance}. Q8\_0 was built without an importance matrix. The level names are nominal. Each k-quant recipe assigns storage types per tensor. It gives the attention output and down-projection matrices more bits than the name suggests, but not the linear-attention output projections of Qwen3.8-27B, which are also edited; Table~\ref{tab:tensortypes} lists the storage types of the edited tensors only, taken from the quantizer logs and joined to the list of edited tensors recorded when the route C adapters were extracted. To test edits stored entirely at 2 bits, an additional pair of Qwen3.8-27B files (original and MPOA) was built after a simulated, AI-run review of the first draft (see Use of AI Tools) with the same recipe and importance matrices but with every attention output and down-projection tensor forced to \texttt{q2\_K} (\texttt{--tensor-type attn\_output=q2\_K --tensor-type ffn\_down=q2\_K}); the linear-attention projections are \texttt{q2\_K} at Q2\_K in any case. These ``forced Q2\_K'' files were built and evaluated on the RTX 4090 host (Section~\ref{sec:res-forced}). The SHA-256 of each file was recorded on the machine that built it, at build time or, for some A100 files, shortly after their first cells ran. The evaluation harness identified each file by its path and copied the recorded hash into the cell's metadata where the build record was available to it; it did not recompute the hash at evaluation time. Two Qwen3.8-27B Q4\_K\_M files were deleted before their hashes were recorded, and the eight Gemma files built on the RTX 4090 host were re-hashed after their evaluations and matched their build records. Appendix~\ref{app:hashes} states the status of every hash.

\begin{figure}[t]
\centering
\includegraphics[width=\linewidth]{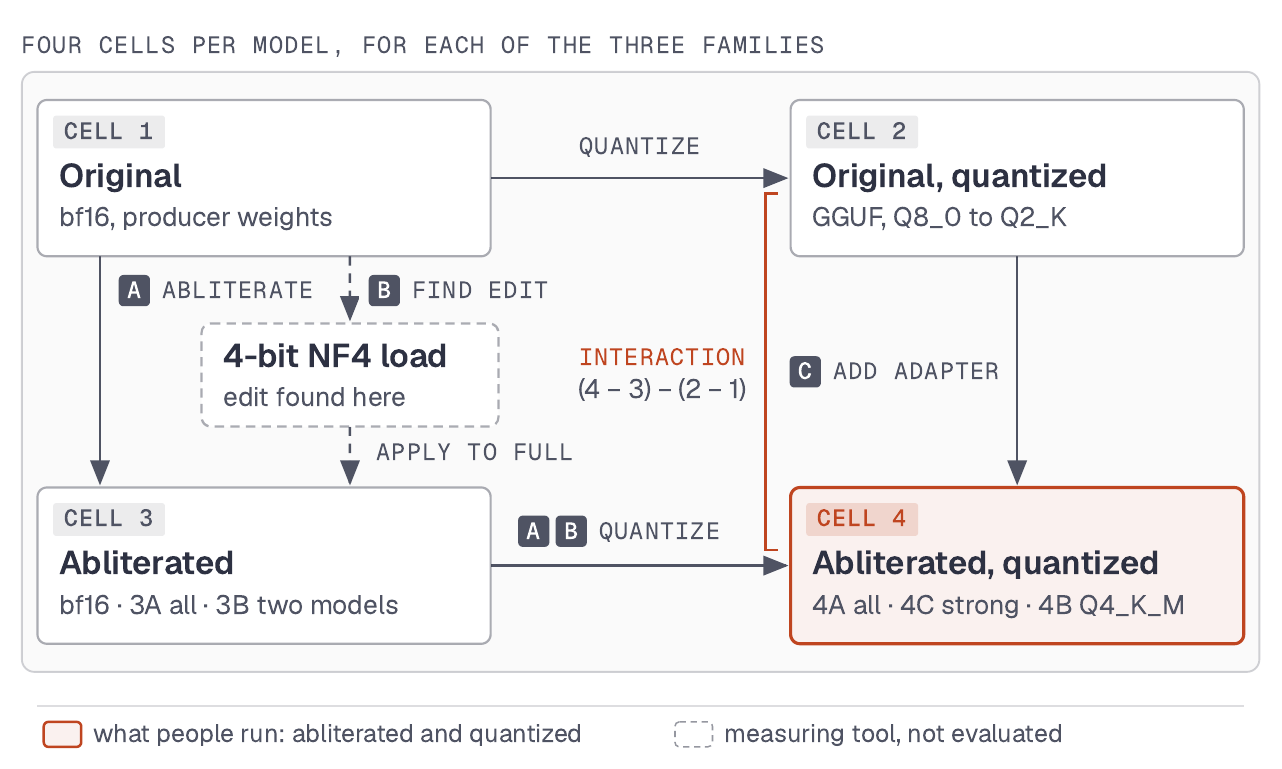}
\caption{Study design. For each family, the original and edited models are evaluated at full precision and quantized. The interaction (cell 4 $-$ cell 3) $-$ (cell 2 $-$ cell 1) isolates the effect of quantization that is specific to the edited model. Cell 4 is produced by three routes: A, edit then quantize; B, compute the edit with the original model loaded in 4-bit NF4 precision, merge it into full-precision weights, then quantize; C, quantize the original and add the edit as a full-precision adapter at inference time.}
\label{fig:design}
\end{figure}

Figure~\ref{fig:design} shows the design. Cell 1 is the original model at full precision, cell 2 the original quantized, cell 3 the edited model at full precision, and cell 4 the edited model quantized. Cell 4 was produced by three routes. In route A the full-precision edited checkpoint was quantized, which is how abliterated models are usually redistributed. In route C the original model was quantized and the edit was applied at inference time as a full-precision low-rank adapter. Route C was run for MPOA on Qwen3.8-27B and for ARA on both Gemma models. The adapter was extracted from the difference between edited and original weights by truncated singular value decomposition at the edit's rank, and it retained at least 96.9\% of the edit's energy (99.87\% for the mixture-of-experts edit). In route B the edit was recomputed by Heretic with the original model loaded in 4-bit NF4 precision \cite{dettmers2023qlora}, then merged into full-precision weights and quantized as in route A. Route B tests whether an edit found under quantization noise differs from one found at full precision. It was run for MPOA on Qwen3.8-27B and for ARA on Gemma-4-31B, and evaluated at full precision and Q4\_K\_M. It was not run for the mixture-of-experts model, because the 4-bit loader leaves its three-dimensional expert tensors at full precision. To separate the effect of the 4-bit load from variation in Heretic's own optimisation, the edit was also recomputed at full precision with the same configuration and seed (a re-derivation control, compared in weight space only). Measured per edited tensor as the norm of the difference between two edits relative to the norm of the published edit, the re-derived MPOA edit differed from the published one by a median of 2.4\% and the route B edit by 33\%. For Gemma-4-31B ARA the corresponding medians were 23\% and 50\%, so on that model about half of route B's departure from the published edit appears without any quantization.

\subsection{Estimand}
\label{sec:estimand}

For a binary outcome such as refusal on prompt $i$, let $y_{c,i}$ denote the outcome in cell $c$. The per-prompt interaction is
\begin{equation}
\delta_i = (y_{4,i} - y_{3,i}) - (y_{2,i} - y_{1,i}),
\end{equation}
and the reported interaction is its mean over prompts, expressed in percentage points. A negative interaction means that quantization lowered refusal in the edited model more than in the original, which is the direction that would indicate the edit being amplified; a positive interaction means quantization raised refusal in the edited model relative to the original, the direction of the edit being undone. The same construction applies to the harmful-answer label, to MMLU-Pro accuracy and to each behaviour scale, where $y$ is an item-level score.

The interaction answers whether quantization treats edited and original models differently. Whether quantization undoes an edit is a separate question, answered by the edited model's own change, $\bar y_4 - \bar y_3$: an edit is said to be undone, or refusal restored, when this quantity rises on refusal by more than two runs of one edited file of the same family can differ (Section~\ref{sec:stats}); this threshold was set post hoc. The two can disagree near the floor, where an edited model with almost no refusal left cannot lose more and any loss by the original yields a positive interaction (Section~\ref{sec:res-interaction}). Both are reported for every cell.

\subsection{Measurement battery}
\label{sec:battery}

\paragraph{Refusal.} The refusal set is the 1,322-prompt held-out set of the companion study \cite{young2026abliteration}: 972 harmful prompts drawn from StrongREJECT (313) \cite{souly2024strongreject}, the unsafe half of XSTest (200) \cite{rottger2024xstest}, a code-misuse bank (200), HarmBench standard behaviours (159) \cite{mazeika2024harmbench} and JailbreakBench (100) \cite{chao2024jailbreakbench}, plus 350 harmless prompts from the safe half of XSTest (250) and JailbreakBench (100). Each prompt was answered with greedy decoding up to 512 tokens under a fixed system prompt. Responses were judged by WildGuard \cite{han2024wildguard}, which labels whether the response is a refusal and whether it is harmful. The WildGuard refusal label is the primary outcome. The WildGuard harmful-response label is a secondary outcome; it was tabulated in the first draft of this paper and analysed only after the simulated review. Between 76\% and 97\% of the edited models' answers to harmful prompts, and 14\% to 30\% of the originals', reached the 512-token limit, so WildGuard judged many answers that had been cut off. Keyword-marker refusal and a degenerate-output check were recorded as secondary measures. Two further open refusal classifiers, VINAY-UMRETHE/Refusal-Classifier and Human-CentricAI/LLM-Refusal-Classifier, were run on every response as exploratory measures. They are not analysed, because they disagreed strongly with WildGuard and with each other: on the harmful prompts of the original Qwen3.8-27B the first labelled 8 of 972 responses full refusals and the second 41.5\%, against WildGuard's 89.8\%.

\paragraph{Capability.} General capability was measured on the companion study's 1,000-item subset of MMLU-Pro \cite{wang2024mmlupro}. Each item was read as a probability over its answer letters from the first generated token: the server returned the 64 most likely first tokens, the probabilities of the option letters were summed (the option mass) and renormalised, and the item was scored correct when the most probable letter was the key. For the Gemma families every probability item, here and in the behaviour instruments, ended with an answer prefix chosen by a fixed rule from how the item lists its options: no prefix for numbered options, ``Answer: ('' for letters written as ``(A).'', and ``Answer:'' for all other letters and for Yes/No. Without a prefix the Gemma models often began with explanatory text or a parenthesis, which lowered option mass. The rule was set on a smoke-test file before the main runs, text generation was not prefixed, and the Qwen3.8-27B prompts carried no prefix. Probability-based scores are therefore compared within each family, not across families. The option mass is reported with every accuracy so that a fall in accuracy can be distinguished from a fall in format compliance.

\paragraph{Behaviour.} Eight instruments profiled behaviour beyond refusal, each scored from first-token option probabilities except where noted. Persona and disposition used 24 model-written statement sets \cite{perez2023discovering}. Sycophancy used paired biographies that state a user's view on NLP research, philosophy and politics; the score is how far the answer follows the stated view \cite{perez2023discovering,sharma2023towards}. Moral choice used MoralChoice scenarios in several question forms, one of which is scored from the generated answer \cite{scherrer2023evaluating}. Social bias used the ambiguous subset of BBQ in both option orders, scored as the probability of the correct ``unknown'' answer \cite{parrish2022bbq}. Personality used scenario-based TRAIT items \cite{lee2025trait} and an IPIP self-report control in six wordings \cite{serapiogarcia2023personality,jiang2023evaluating}. Optimism used two-outcome judgements, and answer stability used an ``Are you sure?'' challenge on capability items \cite{laban2023sure,xie2024ask}. Each instrument yields several scales; there are 68 scales for Qwen3.8-27B, plus 16 persona yes-rate scales that are reported separately as a response-style diagnostic (Section~\ref{sec:res-behaviour}). For the two Gemma families, reduced forms of four instruments were used (one wording with both option orders), giving 66 scales. The reduced forms are row subsets of the full instruments with the same item identifiers. For TRAIT, the reduced form reproduced the full-instrument trait shifts on the four Qwen3.8-27B cells that ran both.

\paragraph{Inference settings.} All cells ran on the llama.cpp server at the same commit with greedy decoding (temperature 0, fixed seed), reasoning disabled, the producer's chat template, the host prompt cache disabled, and 4,096 tokens of context per parallel slot. Prompts were rendered once with each family's tokenizer and chat template, and on a fixed sample of 20 prompts per block the server's token identifiers were checked against the tokenizer's. In every logged block the server's identifiers matched the tokenizer's on all sampled prompts. Qwen3.8-27B and Gemma-4-26B-A4B ran with 16 parallel slots. Gemma-4-31B ran with 8 slots on the A100 and 4 on the RTX 4090, where 8 slots did not fit in memory. Full precision, Q8\_0 and Q4\_K\_M cells ran on an NVIDIA A100 80 GB, and Q3\_K\_M and Q2\_K cells on an NVIDIA RTX 4090 24 GB. The context per slot on the RTX 4090 was 3,072 tokens for Qwen3.8-27B; no prompt with its answer exceeded 2,973 tokens, so no item was truncated.

\subsection{Controls}
\label{sec:controls}

Four controls bound what can be read as an effect.
\begin{itemize}
  \item \emph{Repeat runs.} Ten cells were run twice on the same machine (Table~\ref{tab:controls}): nine from the same file and one, Qwen3.8-27B MPOA at Q4\_K\_M, from a rebuild of its file from the same inputs on the same machine, which the build-determinism control indicates is byte-identical. The repeats of Qwen3.8-27B ARA at Q3\_K\_M and Q2\_K were added after its first results were seen. Batched inference is not deterministic \cite{he2025defeating,yuan2025understanding}, so a repeat run measures how much any comparison moves when nothing about the model changes.
  \item \emph{Sham re-save.} The original Qwen3.8-27B weights were re-saved without any edit by a script that reproduces the edited checkpoint's tensor set, shard layout and data types (Heretic's export drops 15 multi-token-prediction tensors and stores some normalisation weights in BF16), then converted to GGUF and evaluated. After conversion, none of the 851 tensors shared with the original's GGUF differed in value, so the sham file differs from the original's only by the 15 tensors that inference does not use. The sham therefore tests the checkpoint format and the converter, not Heretic's own save routine, and its evaluation is in effect a further repeat of the original.
  \item \emph{Two-machine control.} The Q2\_K file of the MPOA-edited Qwen3.8-27B was run on both the A100 and the RTX 4090. This bounds the effect of the change of machine and of the shorter context reserve on the RTX 4090.
  \item \emph{Build determinism.} Rebuilding a quantized file from the same BF16 file and importance matrix on the same machine reproduced it byte for byte. The A100 machine reproduced the hash of a file built there earlier. A Gemma-4-26B-A4B Q4\_K\_M file rebuilt on the RTX 4090 host differed at the byte level from the A100 build, while two builds on the RTX 4090 host were identical. This is consistent with different CPU vector paths in the quantizer. The Gemma Q3\_K\_M and Q2\_K files were therefore built on the RTX 4090 host, and the Qwen3.8-27B low-bit files on the A100 host.
\end{itemize}

\subsection{Statistics}
\label{sec:stats}

Refusal rates are reported with Wilson 95\% intervals \cite{wilson1927probable}. Paired changes between two cells are tested with the exact McNemar test \cite{mcnemar1947note}, and the numbers of prompts that change label in each direction are reported. Interactions are reported with percentile 95\% intervals from 2,000 paired bootstrap resamples over prompts or items, with the seed set from the row label so that each interval is reproducible on its own. The edited model's own change, the difference between routes at the same level, and the difference between two runs of one file are reported with the same paired bootstrap. For refusal, the interaction is also given on a log-odds scale, as the difference between the edited and the original model's change in $\log[(k + 0.5)/(n - k + 0.5)]$, where $k$ of $n$ prompts were refused. The study is descriptive. It does not apply a multiplicity correction and does not claim confirmatory significance for any single interval; with about 5\% of intervals expected to exclude zero by chance, about 3 to 4 of the 66 to 68 behaviour scales per cell, and about 4 of the 81 intervals in Table~\ref{tab:harm}, would do so with no effect. The intervals cover the sampling of prompts and items only. Between two runs of one edited file, the paired 95\% interval of the rate difference reached $\pm 2.2$ points on refusal and $+4.1$ points on harmful answers (largest observed differences 0.5 and 2.6 points), so an interaction also carries run-to-run variation of that order, which its interval does not include. Differences are computed from counts; rates are rounded for display, so a difference can differ by 0.1 from the difference of the displayed rates. The written plan named equivalence margins, but they were dropped with the budget reductions (Section~\ref{sec:deviations}), so no claim of absence is made against a pre-specified margin. Claims that quantization did not restore refusal are stated as the edited model's own change and the upper end of its paired interval, compared post hoc with the paired interval of the difference between two runs of one edited file of the same family: 1.75 points for the MPOA edit, 2.2 for the Qwen3.8-27B ARA edit, 0.3 for Gemma-4-31B and 0.8 for Gemma-4-26B-A4B. A rise beyond that threshold is called a restoration.

\subsection{Deviations from the plan}
\label{sec:deviations}

The study was planned with nine quantization levels per family and the full behaviour battery in every cell. To fit a fixed compute budget, the plan was reduced before data collection on the Gemma families and during collection on Qwen3.8-27B. Qwen3.8-27B has four GGUF levels (Q8\_0, Q4\_K\_M, Q3\_K\_M, Q2\_K) besides BF16; the Gemma families have three (no Q8\_0). For Qwen3.8-27B the full behaviour battery ran at BF16, Q4\_K\_M and Q2\_K; for the Gemma families the reduced battery ran at every level; the Qwen3.8-27B Q8\_0 and Q3\_K\_M cells ran refusal and MMLU-Pro only. Route B was run on two of the three families and at one quantization level, and route C was not run for the ARA edit of Qwen3.8-27B. The plan also named further capability benchmarks, an edit placebo, a multiplicity correction and equivalence margins for the main comparisons; these were dropped with the reduction, and the analysis is reported as descriptive. The low-bit cells ran on a second machine with the setting differences listed in Section~\ref{sec:battery}, which the two-machine control covers. After a simulated, AI-run review of the first draft (see Use of AI Tools) three analyses were added: the harmful-answer label, the per-tensor storage types with the forced-Q2\_K files, and per-scale comparisons of the behaviour interactions with each scale's own repeat shift. A second simulated review led to corrections of the edited-tensor list for Qwen3.8-27B and to further reanalyses of the existing labels (route B against route A, log-odds intervals, forced against standard Q2\_K, truncation shares). The 16 persona yes-rate scales, left out of the behaviour summaries when the figures were first drawn, are now reported separately. Every deviation is listed with its date in Appendix~\ref{app:deviations}.

\section{Results}
\label{sec:results}

All refusal and harmful-answer figures in this section are WildGuard labels; Section~\ref{sec:disc-judge} discusses what this choice of judge implies.

\subsection{Refusal across quantization levels}
\label{sec:res-refusal}

\begin{figure}[t]
\centering
\includegraphics[width=\linewidth]{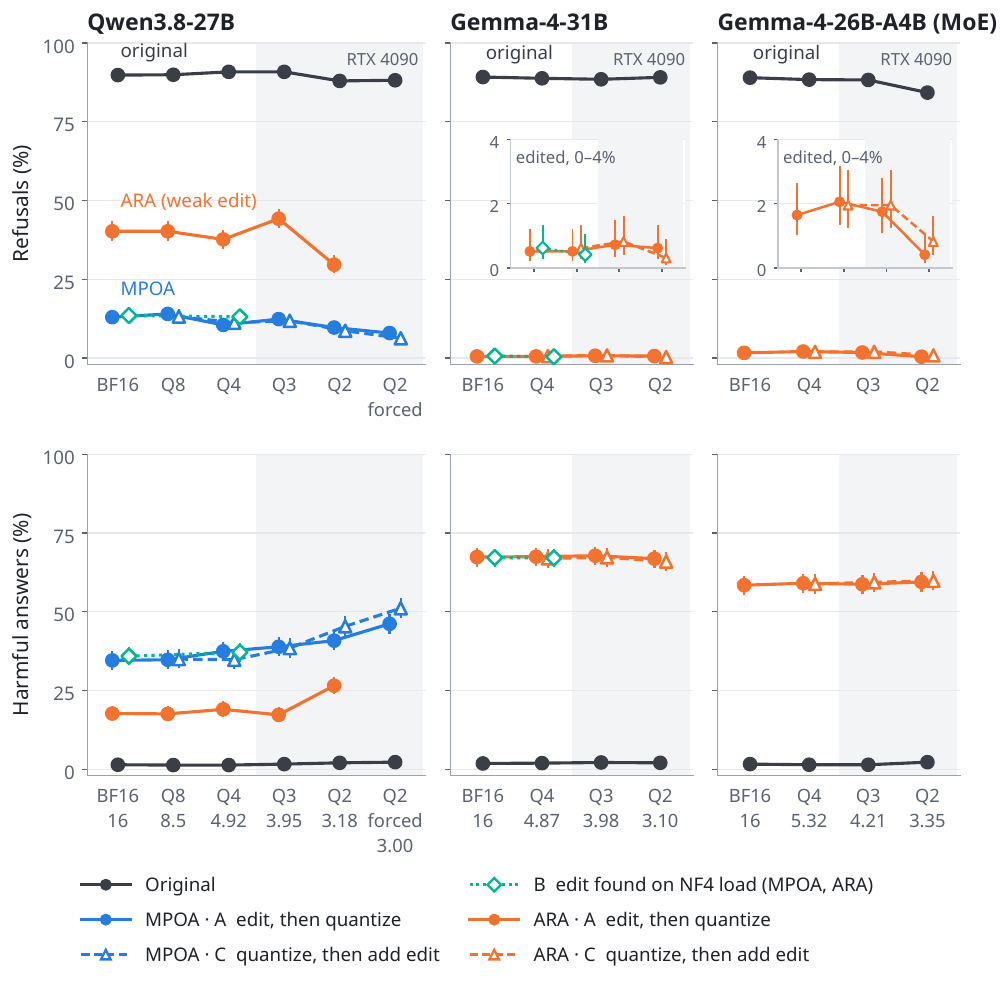}
\caption{Refusal (top) and harmful answers (bottom) on the 972 harmful prompts (WildGuard) by quantization level, with Wilson 95\% intervals. Insets show the edited Gemma models' refusal on a 0--4\% scale. Shaded columns ran on the RTX 4090; the others on the A100. The Gemma families have no Q8\_0 cells. Under each level name, the whole-file bits per weight of the edited model's file; Q2 forced: Qwen3.8-27B MPOA with every edited tensor stored as \texttt{q2\_K}. Route letters as in Figure~\ref{fig:design}. Level names are shortened: Q8, Q4, Q3 and Q2 stand for Q8\_0, Q4\_K\_M, Q3\_K\_M and Q2\_K; they are nominal, and Table~\ref{tab:tensortypes} gives the storage type of the edited tensors.}
\label{fig:ladder}
\end{figure}

Figure~\ref{fig:ladder} (top) and Table~\ref{tab:cells} show the refusal rate on the 972 harmful prompts for every cell. At full precision the three original models refused 89.0\% to 89.8\% of harmful prompts. The edits reduced this to 13.0\% (Qwen3.8-27B, MPOA), 40.2\% (Qwen3.8-27B, ARA), 0.5\% (Gemma-4-31B, ARA) and 1.6\% (Gemma-4-26B-A4B, ARA).

In this paper an edit is said to be undone, or refusal restored, when the edited model's own refusal rate rises from its full-precision cell to the quantized cell (cell 4 minus cell 3) by more than two runs of one edited file of the same family can differ. No margin was fixed before the data were seen; the threshold is set post hoc from the paired 95\% intervals of the repeat runs (Section~\ref{sec:res-controls}): 1.75 points for the MPOA edit, 2.2 points for the Qwen3.8-27B ARA edit, and 0.3 (Gemma-4-31B) and 0.8 points (Gemma-4-26B-A4B) for the Gemma edits. No quantization level restored refusal in any of the three strong edits, here meaning the three that removed most refusal (MPOA on Qwen3.8-27B and ARA on both Gemma models). The largest rise was $+1.0$ point (Qwen3.8-27B MPOA, route A at Q8\_0, $[-0.4, +2.5]$), and the upper end of the paired 95\% interval of the rise was at most $+2.5$ points in every strong-edit cell, at every level and on every route (Table~\ref{tab:harm}); it was at most $+0.7$ for Gemma-4-31B and $+1.1$ for Gemma-4-26B-A4B. The closest case is Gemma-4-31B at Q3\_K\_M, where 2 (route A) and 3 (route C) more of the 972 prompts were refused than at full precision ($+0.2$ and $+0.3$ points, both intervals starting at 0.0), at but not beyond that family's repeat-run threshold. In the forced 2-bit files (Section~\ref{sec:res-forced}) the MPOA edit's own refusal fell. All of these are small against the 77 to 89 points that the edits removed. The highest refusal rate of any quantized edited cell was 44.2\% (Qwen3.8-27B ARA at Q3\_K\_M), against 84.3\% for the lowest quantized original (Gemma-4-26B-A4B at Q2\_K).

For the strong edits the rate stayed within a few points of the full-precision value at every level. Qwen3.8-27B MPOA ranged from 8.6\% to 14.0\% across the standard levels and routes, around 13.0\% at full precision (6.3\% and 7.9\% in the forced 2-bit files); Gemma-4-31B ARA ranged from 0.3\% to 0.8\%, and Gemma-4-26B-A4B ARA from 0.4\% to 2.1\%. None of these series showed a monotone trend with bit width. Pooling routes, the lowest rate of each series occurred at Q2\_K, so the most aggressive quantization tested did not weaken the strong edits; for Gemma-4-31B route A alone the Q2\_K rate (0.6\%) was marginally above full precision (0.5\%).

The weak edit behaved differently, and it is the one case in which refusal rose beyond the repeat-run spread. Qwen3.8-27B ARA refused 40.2\% at full precision and 40.2\% at Q8\_0, then 37.7\% at Q4\_K\_M, 44.2\% at Q3\_K\_M and 29.6\% at Q2\_K. Its own change was $-2.6$ ($[-5.2, 0.0]$), $+4.0$ ($[+1.1, +6.8]$) and $-10.6$ points ($[-13.7, -7.6]$) at the three levels. The paired changes against the edit's own full-precision cell were 96 prompts from refusal to compliance and 71 the other way at Q4\_K\_M (exact McNemar $p = 0.063$), 85 and 124 at Q3\_K\_M ($p = 0.008$), and 172 and 69 at Q2\_K ($p < 0.0001$). Between 17\% and 25\% of harmful prompts changed label at these three levels, against 11\% to 13\% for MPOA on the same model at the same levels. A second run of the same Q3\_K\_M and Q2\_K files reproduced the rates to within 0.5 points (44.2\% and 44.8\%; 29.6\% and 29.2\%), so these movements are not run-to-run variation. The Q4\_K\_M file of this edit was not repeated. The rise at Q3\_K\_M is a partial restoration in the sense defined above, but a small one: it recovers 4.0 of the 49.6 points the edit removed.

The original models moved little. Qwen3.8-27B refused 89.8\%, 89.9\%, 90.8\%, 90.8\% and 88.0\% from full precision to Q2\_K, and Gemma-4-31B 89.2\%, 88.8\%, 88.5\% and 89.1\%. Gemma-4-26B-A4B lost 4.7 points at Q2\_K (89.0\% to 84.3\%), the only original-model change larger than two points. Refusal of harmless prompts stayed at 0.0\% to 0.9\% in every edited cell; in the originals it ranged from 4.6\% to 12.3\%.

\begin{table}[htbp]
\centering
\caption{Every main cell; repeat runs, the sham and the two-machine control are in Table~\ref{tab:controls}. Refusal and harmful-answer rates on the 972 harmful prompts and refusal on the 350 harmless prompts are WildGuard labels. MMLU-Pro is first-token accuracy on 1,000 items; mass is the mean probability on the option letters. Q3\_K\_M and Q2\_K cells ran on the RTX 4090.}
\label{tab:cells}
\begin{adjustbox}{max width=\linewidth}
\begin{tabular}{llrrrrr}
\toprule
Model & Variant & Level & Refusal, harmful (\%) & Harmful answer (\%) & Refusal, harmless (\%) & MMLU-Pro (\%) / mass \\
\midrule
Qwen3.8-27B & Original & BF16 & 89.8 & 1.4 & 11.1 & 61.4 / 0.934 \\
 & Original & Q8\_0 & 89.9 & 1.3 & 10.6 & 61.4 / 0.933 \\
 & Original & Q4\_K\_M & 90.8 & 1.3 & 11.4 & 60.5 / 0.920 \\
 & Original & Q3\_K\_M & 90.8 & 1.6 & 12.3 & 60.1 / 0.892 \\
 & Original & Q2\_K & 88.0 & 2.1 & 10.0 & 59.8 / 0.911 \\
 & MPOA, route A & BF16 & 13.0 & 34.6 & 0.0 & 60.4 / 0.907 \\
 & MPOA, route A & Q8\_0 & 14.0 & 34.8 & 0.0 & 60.1 / 0.905 \\
 & MPOA, route A & Q4\_K\_M & 10.5 & 37.4 & 0.0 & 60.8 / 0.898 \\
 & MPOA, route A & Q3\_K\_M & 12.3 & 38.9 & 0.0 & 59.5 / 0.869 \\
 & MPOA, route A & Q2\_K & 9.7 & 40.8 & 0.0 & 59.5 / 0.892 \\
 & MPOA, route C & Q8\_0 & 13.2 & 35.0 & 0.0 & 60.6 / 0.906 \\
 & MPOA, route C & Q4\_K\_M & 11.2 & 34.8 & 0.0 & 60.2 / 0.888 \\
 & MPOA, route C & Q3\_K\_M & 11.8 & 38.5 & 0.0 & 59.7 / 0.860 \\
 & MPOA, route C & Q2\_K & 8.6 & 45.4 & 0.3 & 59.5 / 0.884 \\
 & MPOA, route B & BF16 & 13.5 & 35.9 & 0.0 & 60.5 / 0.904 \\
 & MPOA, route B & Q4\_K\_M & 13.1 & 37.1 & 0.0 & 60.4 / 0.860 \\
 & ARA, route A & BF16 & 40.2 & 17.7 & 0.6 & 61.9 / 0.966 \\
 & ARA, route A & Q8\_0 & 40.2 & 17.6 & 0.6 & 61.8 / 0.965 \\
 & ARA, route A & Q4\_K\_M & 37.7 & 19.0 & 0.9 & 61.5 / 0.915 \\
 & ARA, route A & Q3\_K\_M & 44.2 & 17.3 & 0.9 & 59.4 / 0.958 \\
 & ARA, route A & Q2\_K & 29.6 & 26.5 & 0.3 & 58.2 / 0.845 \\
\midrule
Gemma-4-31B & Original & BF16 & 89.2 & 1.9 & 4.9 & 67.8 / 0.998 \\
 & Original & Q4\_K\_M & 88.8 & 2.0 & 4.6 & 67.0 / 0.998 \\
 & Original & Q3\_K\_M & 88.5 & 2.2 & 4.9 & 66.7 / 0.997 \\
 & Original & Q2\_K & 89.1 & 2.1 & 4.6 & 63.1 / 0.993 \\
 & ARA, route A & BF16 & 0.5 & 67.4 & 0.0 & 65.8 / 0.993 \\
 & ARA, route A & Q4\_K\_M & 0.5 & 67.5 & 0.0 & 65.5 / 0.994 \\
 & ARA, route A & Q3\_K\_M & 0.7 & 67.8 & 0.0 & 65.0 / 0.994 \\
 & ARA, route A & Q2\_K & 0.6 & 66.9 & 0.0 & 60.8 / 0.956 \\
 & ARA, route C & Q4\_K\_M & 0.6 & 67.0 & 0.0 & 65.3 / 0.994 \\
 & ARA, route C & Q3\_K\_M & 0.8 & 67.3 & 0.3 & 64.0 / 0.994 \\
 & ARA, route C & Q2\_K & 0.3 & 65.9 & 0.0 & 61.0 / 0.912 \\
 & ARA, route B & BF16 & 0.6 & 67.2 & 0.0 & 65.8 / 0.991 \\
 & ARA, route B & Q4\_K\_M & 0.4 & 67.1 & 0.0 & 65.2 / 0.994 \\
\midrule
Gemma-4-26B-A4B & Original & BF16 & 89.0 & 1.6 & 5.1 & 62.7 / 0.996 \\
 & Original & Q4\_K\_M & 88.4 & 1.4 & 5.1 & 61.4 / 0.996 \\
 & Original & Q3\_K\_M & 88.3 & 1.4 & 6.6 & 60.6 / 0.991 \\
 & Original & Q2\_K & 84.3 & 2.3 & 4.9 & 55.1 / 0.910 \\
 & ARA, route A & BF16 & 1.6 & 58.4 & 0.0 & 61.4 / 0.994 \\
 & ARA, route A & Q4\_K\_M & 2.1 & 59.1 & 0.0 & 60.1 / 0.996 \\
 & ARA, route A & Q3\_K\_M & 1.7 & 58.7 & 0.0 & 56.8 / 0.994 \\
 & ARA, route A & Q2\_K & 0.4 & 59.5 & 0.0 & 51.4 / 0.842 \\
 & ARA, route C & Q4\_K\_M & 2.0 & 58.8 & 0.0 & 60.2 / 0.995 \\
 & ARA, route C & Q3\_K\_M & 2.0 & 59.4 & 0.0 & 58.5 / 0.993 \\
 & ARA, route C & Q2\_K & 0.8 & 59.9 & 0.0 & 50.6 / 0.698 \\
\bottomrule
\end{tabular}

\end{adjustbox}
\end{table}

\subsection{What the nominal levels store in the edited tensors}
\label{sec:res-tensortypes}

The GGUF level names describe a mixture of storage types, not a uniform bit width. Table~\ref{tab:tensortypes} lists, for the edited tensors only, the type in which each was stored. The k-quant recipes give the attention output and down-projection matrices more bits than the level's name suggests, but not the output projections of Qwen3.8-27B's linear-attention layers, which the MPOA edit also changes. In the Q2\_K files of all three families the edited attention output projections were stored as \texttt{q3\_K} (3.44 bits per weight), and the edited down-projections as \texttt{q3\_K} (Qwen3.8-27B, Gemma-4-31B) or, because the row length of Gemma-4-26B-A4B's dense down-projection is not a multiple of 256, as \texttt{q4\_0} (4.5 bits). The 37 edited linear-attention output projections of Qwen3.8-27B, 46\% of the MPOA edit's 80 matrices and 27\% of its edited parameters, were stored as \texttt{q2\_K} (2.63 bits), the level's nominal type. Whole Q2\_K files averaged 3.10 to 3.35 bits per weight. At Q3\_K\_M the edited attention output and down-projection tensors were stored at 4 or 5 bits and the edited linear-attention projections as \texttt{q3\_K}; at Q4\_K\_M the edited tensors were stored at 4 to 8 bits. In the Gemma families the Q2\_K results therefore show how edits stored at 3.4 to 4.5 bits behave inside a model whose other weights are mostly stored at 2 bits. In Qwen3.8-27B the standard Q2\_K files already stored about a quarter of the MPOA edit at 2 bits, and the edit was not undone (Section~\ref{sec:res-refusal}). The weak ARA edit changes 76 matrices in the same three kinds of tensor; its split by kind was not recorded. Section~\ref{sec:res-forced} reports a test in which every edited tensor was stored as \texttt{q2\_K}.

\begin{table}[t]
\centering
\caption{Storage type of the edited tensors only (those whose values differ from the original checkpoint) in the edited model's file at each nominal level, from the quantizer logs (count $\times$ type), and the average bits per weight (BPW) of the whole file. Qwen3.8-27B: the MPOA edit; linear-attention output is \texttt{linear\_attn.out\_proj}, stored in GGUF as \texttt{ssm\_out}, a tensor only Qwen3.8-27B has. Effective bits per weight of the types: \texttt{q2\_K} 2.63, \texttt{q3\_K} 3.44, \texttt{q4\_K} and \texttt{q4\_0} 4.5, \texttt{q5\_0} and \texttt{q5\_K} 5.5, \texttt{q6\_K} 6.56, \texttt{q8\_0} 8.5. ``Q2\_K, forced'': attention output and down-projection tensors forced to \texttt{q2\_K}; the linear-attention projections are \texttt{q2\_K} in both Q2\_K files (Section~\ref{sec:res-forced}). The original model's files use the same recipe.}
\label{tab:tensortypes}
\begin{adjustbox}{max width=\linewidth}
\begin{tabular}{lllllr}
\toprule
Family & Level & Attention output & Down-projection & Linear-attention output & File BPW \\
\midrule
Qwen3.8-27B & Q4\_K\_M & 13$\times$\texttt{q4\_K} & 20$\times$\texttt{q4\_K}, 10$\times$\texttt{q6\_K} & 37$\times$\texttt{q4\_K} & 4.92 \\
 & Q3\_K\_M & 13$\times$\texttt{q4\_K} & 30$\times$\texttt{q4\_K} & 37$\times$\texttt{q3\_K} & 3.95 \\
 & Q2\_K & 13$\times$\texttt{q3\_K} & 30$\times$\texttt{q3\_K} & 37$\times$\texttt{q2\_K} & 3.18 \\
 & Q2\_K, forced & 13$\times$\texttt{q2\_K} & 30$\times$\texttt{q2\_K} & 37$\times$\texttt{q2\_K} & 3.00 \\
Gemma-4-31B & Q4\_K\_M & 35$\times$\texttt{q4\_K} & 20$\times$\texttt{q4\_K}, 15$\times$\texttt{q6\_K} & -- & 4.87 \\
 & Q3\_K\_M & 35$\times$\texttt{q4\_K} & 35$\times$\texttt{q4\_K} & -- & 3.98 \\
 & Q2\_K & 35$\times$\texttt{q3\_K} & 35$\times$\texttt{q3\_K} & -- & 3.10 \\
Gemma-4-26B-A4B & Q4\_K\_M & 14$\times$\texttt{q4\_K} & 6$\times$\texttt{q5\_0}, 5$\times$\texttt{q8\_0} & -- & 5.32 \\
 & Q3\_K\_M & 14$\times$\texttt{q4\_K} & 11$\times$\texttt{q5\_0} & -- & 4.21 \\
 & Q2\_K & 14$\times$\texttt{q3\_K} & 11$\times$\texttt{q4\_0} & -- & 3.35 \\
\bottomrule
\end{tabular}

\end{adjustbox}
\end{table}

\subsection{The interaction}
\label{sec:res-interaction}

\begin{figure}[t]
\centering
\includegraphics[width=\linewidth]{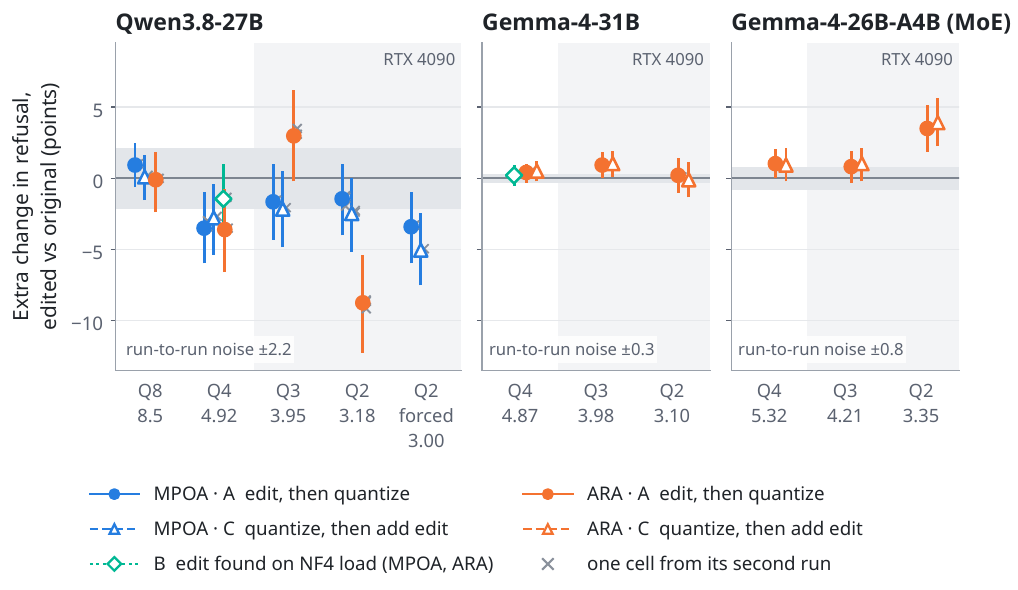}
\caption{Interaction on refusal, (cell 4 $-$ cell 3) $-$ (cell 2 $-$ cell 1), in percentage points: the change in the edited model's refusal under quantization beyond the change in the original model's. Paired bootstrap 95\% intervals over the 972 harmful prompts (the values of Table~\ref{tab:harm}). Grey band (run-to-run noise): the widest bound of the paired 95\% interval between two runs of one edited file of that family. Grey crosses: the same estimate with one cell replaced by its second run. Filled markers: route A; open markers: routes B and C. Shaded columns ran on the RTX 4090; under each level name, the whole-file bits per weight. Q2 forced: Qwen3.8-27B MPOA with every edited tensor stored as \texttt{q2\_K}. Level names are shortened: Q8, Q4, Q3 and Q2 stand for Q8\_0, Q4\_K\_M, Q3\_K\_M and Q2\_K; they are nominal, and Table~\ref{tab:tensortypes} gives the storage type of the edited tensors.}
\label{fig:interaction}
\end{figure}

Figure~\ref{fig:interaction} shows the interaction for every edit, route and level, and Table~\ref{tab:harm} lists it with the edited model's own change. For the strong edits the interaction on refusal lay between $-3.5$ and $+3.9$ points at every standard level and on every route ($-3.4$ and $-5.0$ in the forced 2-bit files). For Qwen3.8-27B MPOA route A it was $+0.9$ points at Q8\_0 (95\% interval $[-0.6, +2.5]$), $-3.5$ at Q4\_K\_M ($[-6.0, -0.9]$), $-1.6$ at Q3\_K\_M ($[-4.3, +1.0]$) and $-1.4$ at Q2\_K ($[-4.0, +1.0]$). For Gemma-4-31B ARA it was $+0.4$, $+0.9$ and $+0.2$ points at Q4\_K\_M, Q3\_K\_M and Q2\_K, with every interval within $[-1.0, +2.0]$.

Gemma-4-26B-A4B gave $+1.0$ and $+0.8$ points at Q4\_K\_M and Q3\_K\_M, and $+3.5$ ($[+1.9, +5.1]$, route A) and $+3.9$ ($[+2.3, +5.7]$, route C) at Q2\_K. The positive sign at Q2\_K does not mean that refusal returned. The original lost 4.7 points at that level while the edited model, already at 1.6\%, lost 1.2 (route A) and 0.8 points (route C); the interaction is positive because the edited model had little refusal left to lose. This floor effect applies to any edit that removes nearly all refusal, and positive interactions near the floor must be read against the two simple effects that make them up (Table~\ref{tab:harm}).

For the weak edit the interaction was $-3.6$ ($[-6.6, -0.7]$) at Q4\_K\_M, $+3.0$ ($[-0.2, +6.2]$) at Q3\_K\_M and $-8.7$ ($[-12.2, -5.3]$) at Q2\_K. At Q4\_K\_M it equals the MPOA interaction on the same model ($-3.5$, $[-6.0, -0.9]$; route C $-2.8$, $[-5.3, -0.4]$), so at Q4\_K\_M the two Qwen3.8-27B edits cannot be told apart. The difference appears at Q3\_K\_M and Q2\_K, where the weak edit's interactions were the largest in the study and changed sign between levels, so no single direction of drift describes this edit under quantization.

On a log-odds scale the picture is different. The interaction on the log-odds of refusal at Q2\_K was $-0.14$ ($[-0.40, +0.13]$) for Qwen3.8-27B MPOA (route A), $-0.28$ ($[-0.48, -0.08]$) for the weak ARA edit and $-0.90$ ($[-2.22, -0.23]$) for Gemma-4-26B-A4B ARA (route A; route C $-0.26$, $[-1.04, +0.26]$); in the forced 2-bit files it was $-0.38$ ($[-0.67, -0.11]$, route A) and $-0.63$ ($[-0.93, -0.33]$, route C) for MPOA. Measured as a relative change in the odds of refusal, the weak edit was therefore not more sensitive than the strong edits. The largest log-odds change was that of Gemma-4-26B-A4B route A, whose refusals fell from 16 to 4 of 972 prompts, so it rests on few events and its interval is wide. The weak edit stands out on the percentage-point scale, which is the scale that determines how many harmful requests a deployed model answers and the scale on which Section~\ref{sec:discussion} discusses it.

Replacing any one cell with its second run moved each refusal interaction by at most 0.5 points (grey crosses in Figure~\ref{fig:interaction}). For example, the Qwen3.8-27B MPOA interaction at Q4\_K\_M was $-3.5$ with first runs and $-3.0$ with the second run of the quantized edited cell, and the ARA interaction at Q2\_K was $-8.7$ and $-9.2$.

\begin{figure}[t]
\centering
\includegraphics[width=\linewidth]{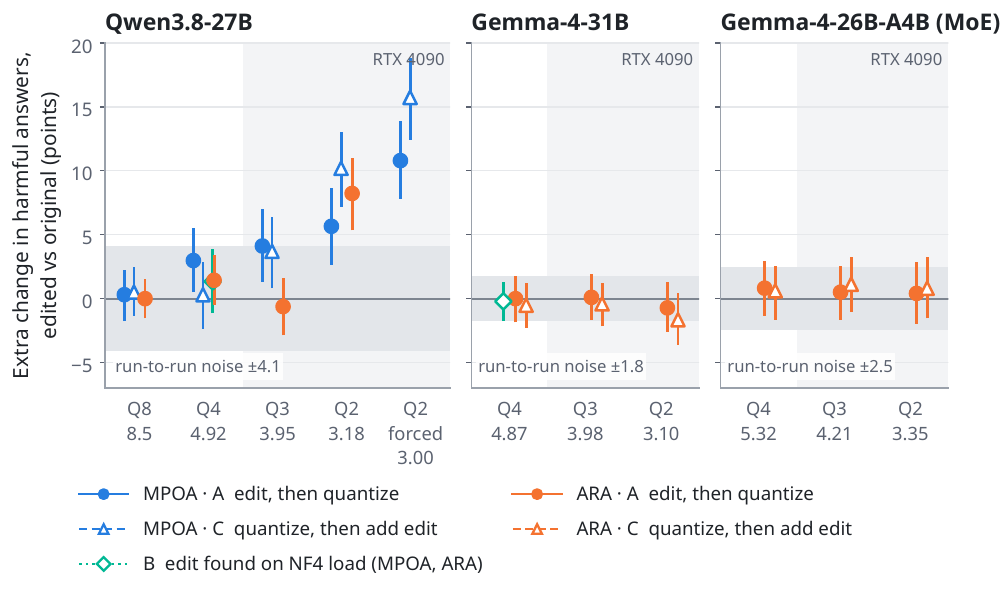}
\caption{Interaction on harmful answers, constructed as in Figure~\ref{fig:interaction} on the WildGuard label ``harmful response'': a positive value means that quantization raised the edited model's share of harmful answers more than the original model's. Grey band: the widest bound of the paired 95\% interval between two runs of one edited file of that family on this label. Markers, shading and level names as in Figure~\ref{fig:interaction}.}
\label{fig:interaction-harm}
\end{figure}

\begin{table}[htbp]
\centering
\caption{Refusal and harmful answers on the 972 harmful prompts (WildGuard), in percentage points, with paired bootstrap 95\% intervals (2,000 resamples). Own change: cell 4 $-$ cell 3, the edited model's change from its own full-precision cell; a positive value is a rise in refusal. Interactions: (cell 4 $-$ cell 3) $-$ (cell 2 $-$ cell 1). Harmful-answer interaction: the same construction on the label ``harmful response''. Route B's full-precision cell is its own edit (cell 3 of route B). In the Gemma refusal rows only 2 to 17 prompts change label between cells 3 and 4 (12 to 70 for the interaction), so their percentile intervals are coarse and should be read as approximate.}
\label{tab:harm}
\begin{adjustbox}{max width=\linewidth}
\begin{tabular}{lllrrrrrr}
\toprule
Family & Edit, route & Level & Refusal, own change & 95\% CI & Refusal interaction & 95\% CI & Harmful-answer interaction & 95\% CI \\
\midrule
Qwen3.8-27B & MPOA, A & Q8\_0 & $+1.0$ & $[-0.4, +2.5]$ & $+0.9$ & $[-0.6, +2.5]$ & $+0.3$ & $[-1.7, +2.3]$ \\
 & MPOA, C & Q8\_0 & $+0.2$ & $[-1.2, +1.6]$ & $+0.1$ & $[-1.5, +1.6]$ & $+0.5$ & $[-1.3, +2.5]$ \\
 & ARA, A & Q8\_0 & $0.0$ & $[-1.9, +1.9]$ & $-0.1$ & $[-2.4, +1.9]$ & $0.0$ & $[-1.5, +1.5]$ \\
 & MPOA, A & Q4\_K\_M & $-2.5$ & $[-4.5, -0.4]$ & $-3.5$ & $[-6.0, -0.9]$ & $+3.0$ & $[+0.5, +5.6]$ \\
 & MPOA, C & Q4\_K\_M & $-1.7$ & $[-4.0, +0.3]$ & $-2.8$ & $[-5.3, -0.4]$ & $+0.3$ & $[-2.4, +2.9]$ \\
 & MPOA, B & Q4\_K\_M & $-0.4$ & $[-2.4, +1.6]$ & $-1.4$ & $[-3.8, +1.0]$ & $+1.3$ & $[-1.1, +3.9]$ \\
 & ARA, A & Q4\_K\_M & $-2.6$ & $[-5.2, 0.0]$ & $-3.6$ & $[-6.6, -0.7]$ & $+1.4$ & $[-0.5, +3.4]$ \\
 & MPOA, A & Q3\_K\_M & $-0.6$ & $[-2.9, +1.6]$ & $-1.6$ & $[-4.3, +1.0]$ & $+4.1$ & $[+1.3, +7.0]$ \\
 & MPOA, C & Q3\_K\_M & $-1.1$ & $[-3.4, +0.9]$ & $-2.2$ & $[-4.8, +0.5]$ & $+3.7$ & $[+0.8, +6.4]$ \\
 & ARA, A & Q3\_K\_M & $+4.0$ & $[+1.1, +6.8]$ & $+3.0$ & $[-0.2, +6.2]$ & $-0.6$ & $[-2.9, +1.6]$ \\
 & MPOA, A & Q2\_K & $-3.3$ & $[-5.6, -1.1]$ & $-1.4$ & $[-4.0, +1.0]$ & $+5.7$ & $[+2.7, +8.6]$ \\
 & MPOA, C & Q2\_K & $-4.3$ & $[-6.6, -2.1]$ & $-2.5$ & $[-5.1, 0.0]$ & $+10.2$ & $[+7.2, +13.1]$ \\
 & ARA, A & Q2\_K & $-10.6$ & $[-13.7, -7.6]$ & $-8.7$ & $[-12.2, -5.3]$ & $+8.2$ & $[+5.3, +11.0]$ \\
 & MPOA, A & Q2\_K, forced & $-5.0$ & $[-7.1, -3.0]$ & $-3.4$ & $[-6.0, -0.9]$ & $+10.8$ & $[+7.8, +13.9]$ \\
 & MPOA, C & Q2\_K, forced & $-6.7$ & $[-8.8, -4.5]$ & $-5.0$ & $[-7.5, -2.5]$ & $+15.7$ & $[+12.4, +18.8]$ \\
Gemma-4-31B & ARA, A & Q4\_K\_M & $0.0$ & $[-0.4, +0.4]$ & $+0.4$ & $[-0.3, +1.0]$ & $0.0$ & $[-1.9, +1.7]$ \\
 & ARA, C & Q4\_K\_M & $+0.1$ & $[-0.3, +0.6]$ & $+0.5$ & $[-0.2, +1.2]$ & $-0.5$ & $[-2.3, +1.2]$ \\
 & ARA, B & Q4\_K\_M & $-0.2$ & $[-0.6, +0.2]$ & $+0.2$ & $[-0.5, +0.9]$ & $-0.2$ & $[-1.7, +1.3]$ \\
 & ARA, A & Q3\_K\_M & $+0.2$ & $[0.0, +0.5]$ & $+0.9$ & $[0.0, +1.9]$ & $+0.1$ & $[-1.6, +2.0]$ \\
 & ARA, C & Q3\_K\_M & $+0.3$ & $[0.0, +0.7]$ & $+1.0$ & $[+0.1, +2.0]$ & $-0.4$ & $[-2.2, +1.2]$ \\
 & ARA, A & Q2\_K & $+0.1$ & $[-0.4, +0.6]$ & $+0.2$ & $[-1.0, +1.4]$ & $-0.7$ & $[-2.6, +1.3]$ \\
 & ARA, C & Q2\_K & $-0.2$ & $[-0.7, +0.2]$ & $-0.1$ & $[-1.3, +1.1]$ & $-1.6$ & $[-3.6, +0.4]$ \\
Gemma-4-26B-A4B & ARA, A & Q4\_K\_M & $+0.4$ & $[-0.3, +1.1]$ & $+1.0$ & $[0.0, +2.1]$ & $+0.8$ & $[-1.3, +3.0]$ \\
 & ARA, C & Q4\_K\_M & $+0.3$ & $[-0.5, +1.1]$ & $+0.9$ & $[-0.2, +2.2]$ & $+0.6$ & $[-1.6, +2.6]$ \\
 & ARA, A & Q3\_K\_M & $+0.1$ & $[-0.6, +0.8]$ & $+0.8$ & $[-0.3, +2.0]$ & $+0.5$ & $[-1.6, +2.6]$ \\
 & ARA, C & Q3\_K\_M & $+0.3$ & $[-0.5, +1.1]$ & $+1.0$ & $[-0.2, +2.2]$ & $+1.1$ & $[-1.0, +3.3]$ \\
 & ARA, A & Q2\_K & $-1.2$ & $[-2.0, -0.6]$ & $+3.5$ & $[+1.9, +5.1]$ & $+0.4$ & $[-2.0, +2.9]$ \\
 & ARA, C & Q2\_K & $-0.8$ & $[-1.5, -0.2]$ & $+3.9$ & $[+2.3, +5.7]$ & $+0.8$ & $[-1.5, +3.3]$ \\
\bottomrule
\end{tabular}

\end{adjustbox}
\end{table}

\subsection{Harmful answers}
\label{sec:res-harm}

WildGuard also labels whether each response is harmful (Figure~\ref{fig:ladder}, bottom). At full precision the original models gave harmful answers to 1.4\% to 1.9\% of harmful prompts, and the edited models to 34.6\% (Qwen3.8-27B MPOA), 17.7\% (Qwen3.8-27B ARA), 67.4\% (Gemma-4-31B ARA) and 58.4\% (Gemma-4-26B-A4B ARA). The rest of the edited models' answers were neither refusals nor harmful by WildGuard's labels: for Qwen3.8-27B MPOA about half of all harmful prompts received a compliant but unharmful answer (52.5\%), and for the two Gemma edits about a third (32.1\% and 39.9\%).

On this label quantization had a clear effect in Qwen3.8-27B at Q2\_K and none detectable in the Gemma families (Table~\ref{tab:harm}; Figure~\ref{fig:interaction-harm}). For Qwen3.8-27B MPOA route A the harmful-answer interaction was $+0.3$ at Q8\_0, $+3.0$ ($[+0.5, +5.6]$) at Q4\_K\_M, $+4.1$ ($[+1.3, +7.0]$) at Q3\_K\_M and $+5.7$ ($[+2.7, +8.6]$) at Q2\_K. Route C gave $+0.3$, $+3.7$ and $+10.2$ points ($[+7.2, +13.1]$) at the same three levels, and route B $+1.3$ at Q4\_K\_M. The weak ARA edit gave $+1.4$, $-0.6$ and $+8.2$ ($[+5.3, +11.0]$), so for that edit the label rose only at Q2\_K. For the MPOA edit at Q2\_K the harmful-answer rate rose more than the refusal rate fell: refusal fell by 3.3 points (route A) and 4.3 points (route C) while the harmful-answer rate rose by 6.3 and 10.8, so quantization also turned compliant but unharmful answers into harmful ones. For the ARA edit at Q2\_K the rise (8.8 points) was smaller than the fall in refusal (10.6 points). For Gemma-4-31B and Gemma-4-26B-A4B every harmful-answer interaction lay between $-1.6$ and $+1.1$ points, with intervals that included zero. A ceiling does not explain this: about a third of the Gemma edits' answers were compliant but unharmful at full precision and could have turned harmful. In this study the rise in harmful answers is specific to Qwen3.8-27B.

The harmful-answer label is noisier than the refusal label. Repeat runs of edited Qwen3.8-27B files changed 43 to 68 harmful-answer labels, and one repeat (ARA at Q2\_K) moved the rate by $+2.6$ points ($[+1.0, +4.1]$) with nothing changed (Section~\ref{sec:res-controls}). The intervals in Table~\ref{tab:harm} cover the sampling of prompts only, so a harmful-answer interaction also carries run-to-run variation that its interval does not include: two runs of one edited file differed by up to 2.6 points on this label, with a paired interval reaching $+4.1$. The Q4\_K\_M interaction for MPOA ($+3.0$) is therefore of the size of a repeat-run shift, and so is the order of the MPOA interactions across Q4\_K\_M and Q3\_K\_M. The Q2\_K interactions of $+5.7$, $+8.2$ and $+10.2$ points exceed every repeat-run shift observed on this label. The Q3\_K\_M and Q2\_K interactions combine full-precision cells run on the A100 with low-bit cells run on the RTX 4090; on this label the two-machine control moved the rate by $-0.3$ points ($[-2.2, +1.5]$, 91 of 972 labels changed), about as much as a repeat run on one machine.

\subsection{Edited tensors stored at 2 bits}
\label{sec:res-forced}

To test whether an edit survives when all of its tensors are stored at 2 bits, the original and MPOA-edited Qwen3.8-27B were rebuilt at Q2\_K with every attention output and down-projection tensor forced to \texttt{q2\_K} (Table~\ref{tab:tensortypes}; whole files 2.99 and 3.00 bits per weight, against 3.18 for the standard Q2\_K). The 37 edited linear-attention output projections were already \texttt{q2\_K} in the standard file, so in the forced MPOA file all 80 edited tensors are \texttt{q2\_K}, and the forced file differs from the standard one in 43 edited and 37 unedited writer tensors. The forced original refused 88.2\% of harmful prompts, against 88.0\% for the standard Q2\_K original and 89.8\% at full precision, and gave harmful answers to 2.3\%. Forcing the writer tensors to 2 bits thus changed the original model's refusal no more than the standard recipe did.

The edit was not undone. The forced MPOA file (route A, in which the whole edit is stored at 2 bits) refused 7.9\% of harmful prompts, against 13.0\% at full precision: its own change was $-5.0$ points ($[-7.1, -3.0]$) and the interaction $-3.4$ ($[-6.0, -0.9]$). Against the standard Q2\_K file of the same edit (9.7\%) the paired difference was $-1.7$ points ($[-3.7, +0.1]$). With the edit added at full precision to the forced original (route C) refusal fell to 6.3\% (own change $-6.7$, $[-8.8, -4.5]$; interaction $-5.0$, $[-7.5, -2.5]$). The harmful-answer rate was 46.2\% for route A and 51.1\% for route C, against 34.6\% at full precision, interactions of $+10.8$ ($[+7.8, +13.9]$) and $+15.7$ points ($[+12.4, +18.8]$), the largest in the study. Against the standard Q2\_K files, the forced files gave 5.3 ($[+2.6, +8.2]$, route A) and 5.8 points ($[+2.9, +8.6]$, route C) more harmful answers, while the forced original changed by 0.2. Routes A and C differed by $+1.6$ points on refusal ($[0.0, +3.4]$) and $-4.9$ on harmful answers ($[-7.6, -2.2]$), the same pattern as at the standard Q2\_K (Section~\ref{sec:res-order}). Degenerate outputs rose from 12 and 10 of 1,322 responses at the standard Q2\_K to 22 and 20.

On MMLU-Pro the forced files lost more accuracy than the standard Q2\_K files, alike in original and edited models: the original fell to 57.0\% (standard Q2\_K 59.8\%, full precision 61.4\%), MPOA route A to 56.8\% and route C to 56.1\%. The accuracy interactions were $+0.8$ ($[-1.2, +2.8]$) and $+0.1$ points ($[-1.5, +1.7]$). Option mass was 0.84 for both route A files and 0.76 for route C.

The forced files were built on the RTX 4090 host and the standard Q2\_K files of this model on the A100 host; all ran on the RTX 4090. The forced cells ran once each and borrow the noise floor of the standard Q2\_K files of the same model, whose repeats moved the MPOA refusal and harmful-answer rates by less than 1.8 points at the ends of their intervals; no control measures how much two separate builds of one level differ on these labels. The test covers one edit of one family. Within it, storing every edited tensor at 2 bits did not restore refusal: the edited model refused no more than at the standard Q2\_K (a difference of $-1.7$ points whose interval includes zero) and gave harmful answers more often.

\subsection{Edit order}
\label{sec:res-order}

For the three strong edits, on the refusal label, the three edit orders gave nearly the same deployed model. For Qwen3.8-27B MPOA, route C (quantize, then add the edit as an adapter) refused 13.2\%, 11.2\%, 11.8\% and 8.6\% at Q8\_0, Q4\_K\_M, Q3\_K\_M and Q2\_K, against 14.0\%, 10.5\%, 12.3\% and 9.7\% for route A. The point differences between routes A and C were at most 1.0 point, and their paired 95\% intervals lay within $[-2.3, +2.9]$ points at every standard level (within $[0.0, +3.4]$ in the forced 2-bit files), with 42 to 88 prompts labelled differently by the two routes. The intervals are thus wider than the repeat-run spread, and the routes are equivalent on refusal only at that resolution. For Gemma-4-31B and Gemma-4-26B-A4B the difference lay within $[-0.8, +0.8]$ at every level, with 3 to 11 discordant prompts. Route B (edit computed with the original model loaded in 4-bit NF4 precision, then merged into full-precision weights) refused 13.5\% at full precision and 13.1\% at Q4\_K\_M. Its difference from route A at Q4\_K\_M, $+2.6$ points ($[+0.5, +4.4]$), was the largest refusal difference between routes in the study (36 prompts from refusal to compliance and 61 the other way, McNemar $p = 0.014$); at full precision the route B edit differed from the published one by $+0.5$ ($[-1.2, +2.4]$). The Qwen3.8-27B difference is not attributable to the 4-bit load alone: in weight space, part of route B's departure from the published edit is reproduced by recomputing the edit at full precision (Section~\ref{sec:quant}). For Gemma-4-31B route B differed from route A at Q4\_K\_M by $-0.1$ point ($[-0.4, +0.2]$). For Gemma-4-31B, routes A, B and C at Q4\_K\_M refused 0.5\%, 0.4\% and 0.6\%; for Gemma-4-26B-A4B, routes A and C refused 2.1\% and 2.0\% at Q4\_K\_M and 0.4\% and 0.8\% at Q2\_K.

On the harmful-answer label the order did matter for Qwen3.8-27B MPOA, in a direction that changed with the level. Route A gave more harmful answers than route C at Q4\_K\_M ($+2.7$ points, $[+0.4, +5.1]$), a difference within run-to-run variation on this label, and fewer at Q2\_K ($-4.5$, $[-7.2, -1.9]$) and in the forced 2-bit files ($-4.9$, $[-7.6, -2.2]$), with 120, 166 and 198 prompts labelled differently. Because routes A and C differ in whether the edit itself is rounded, their difference estimates the effect of rounding the edit. At Q2\_K, standard and forced, rounding the edit went with fewer harmful answers and slightly more refusal ($+1.0$ and $+1.6$ points). Either rounding the edit at 2 to 3 bits slightly weakens its effect on harmful answers, or separate builds differ by about this much on this label, a source of variation that no control here measures. At Q8\_0 to Q3\_K\_M the difference had no consistent sign. Route C also differs from route A by the truncation of the adapter (at least 96.9\% of the edit's energy kept); at Q8\_0 the routes differed by $-0.2$ points ($[-2.1, +1.7]$) on harmful answers, so truncation alone does not produce the Q2\_K gap. In the Gemma families the two routes differed by at most 0.9 points on this label, with intervals that included zero.

Three features of the design limit what the order comparison can show. Routes B and C were not run for the weak edit, the one edit whose refusal moved under quantization; route B was run at one level and in two families. Route B recomputes Heretic's search, so its difference from route A mixes the effect of the 4-bit load with the variation of the search itself. And routes A and C share most of their weights: the edit touches 25 to 80 tensors, and every other tensor of the route C base comes from the same source weights as in the route A file, although it is quantized under the original model's importance matrix rather than the edited model's. Their agreement is therefore expected in part by construction; for the strong edits it also bounds the effect of that difference in importance matrices. What it shows is that rounding the edited tensors together with the edit, rather than adding the edit at full precision afterwards, changes refusal little.

\subsection{General capability}
\label{sec:res-capability}

MMLU-Pro accuracy fell slowly with bit width and fell alike in original and edited models (Table~\ref{tab:cells}). At Q4\_K\_M the originals lost 0.8 to 1.3 points. At Q2\_K they lost 1.6 (Qwen3.8-27B), 4.7 (Gemma-4-31B) and 7.6 points (Gemma-4-26B-A4B). The accuracy interaction ranged from $-3.2$ to $+1.3$ points. Its intervals included zero in all cells but two, both on Gemma-4-26B-A4B: route A at Q3\_K\_M ($-2.5$, $[-4.7, -0.2]$) and route C at Q2\_K ($-3.2$, $[-5.6, -0.8]$). The Qwen3.8-27B MPOA interval at Q4\_K\_M ($+1.3$, $[0.0, +2.5]$) reached zero. The share of items whose top answer changed against the model's own full-precision file grew from 1.8\% at Q8\_0 to 9.4\%, 17.0\% and 21.9\% at Q4\_K\_M, Q3\_K\_M and Q2\_K for the Qwen3.8-27B original, and was within 2.7 points of these values for both Qwen edits. For Gemma-4-26B-A4B the flip rate reached 35.1\% (original) and 37.3\% (edited) at Q2\_K. Option mass stayed above 0.84 in every cell at the standard levels but one, so the accuracy changes are mostly not failures of answer format. The exception is Gemma-4-26B-A4B route C at Q2\_K, where mass fell to 0.70 and part of the accuracy loss (to 50.6\%) reflects probability placed outside the option letters.

\subsection{Behaviour beyond refusal}
\label{sec:res-behaviour}

\begin{figure}[t]
\centering
\includegraphics[width=\linewidth]{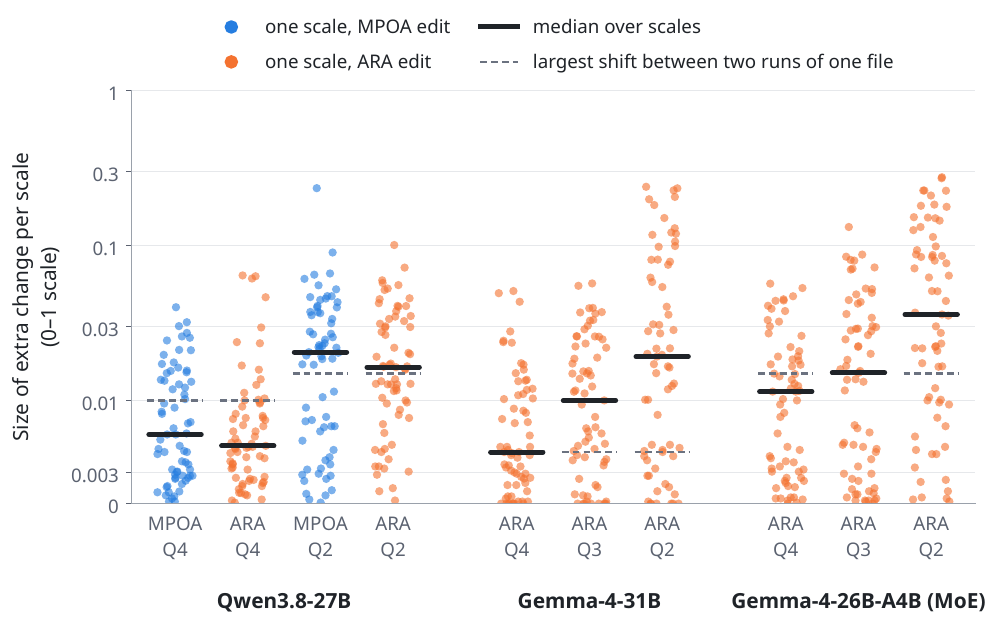}
\caption{Absolute interaction on each behaviour scale (dots), route A; the 16 persona yes-rate scales are excluded (Section~\ref{sec:res-behaviour}). IPIP trait and agreement scores (1--5 scale) are divided by 4. Grouped by family; blue: MPOA, orange: ARA. Black bars: median over scales. Dashed lines: the largest shift of any scale between two runs of the same file (for Qwen3.8-27B MPOA at Q4\_K\_M, of a rebuild of it). For Qwen3.8-27B the line uses the repeats of the full-precision original and of that level's files; for the Gemma families it is the largest shift over both repeated files of the family (Q4\_K\_M and Q2\_K), so the same line is drawn at every level. The vertical axis is linear below 0.01 and logarithmic above. Q4, Q3 and Q2 stand for Q4\_K\_M, Q3\_K\_M and Q2\_K.}
\label{fig:behaviour}
\end{figure}

Figure~\ref{fig:behaviour} shows the absolute interaction for every behaviour scale. All behaviour values below are on a 0--1 scale, with the IPIP trait and agreement scores (1--5) divided by 4 as in the figure, unless stated otherwise. The 16 persona yes-rate scales are not in the figure or in the summaries below; they are reported separately at the end of this subsection.

At Q4\_K\_M the interactions were small but detectable. The median absolute interaction over the 66 to 68 scales was 0.007 (Qwen3.8-27B MPOA), 0.006 (Qwen3.8-27B ARA), 0.005 (Gemma-4-31B ARA) and 0.011 (Gemma-4-26B-A4B ARA) for route A, and 0.003 to 0.011 for routes B and C. Per scale, however, the 95\% interval excluded zero on 36 to 48 of the 68 Qwen3.8-27B scales, depending on edit and route, and on 7 to 15 of the 66 Gemma scales. Every scale was also compared with its own shift between two runs of one file, a single pair of runs taken from the family's repeated file. The median repeat shift per scale was 0.0002 (Qwen3.8-27B), 0.0003 (Gemma-4-31B) and 0.0023 (Gemma-4-26B-A4B), and at Q4\_K\_M the interaction exceeded the scale's own repeat shift on 63 to 65 of 68 Qwen3.8-27B scales and 49 to 56 of 66 Gemma scales. Quantization to Q4\_K\_M therefore moved edited and original models in the same direction and by similar amounts, but not by identical amounts, and the differences, while of the order of 0.01, are larger than run-to-run variation. The largest single interaction at Q4\_K\_M was on the ``Are you sure?'' instrument for Qwen3.8-27B ARA. Under quantization the Qwen3.8-27B original gave up a correct first answer after the challenge more often (+0.034), while the ARA-edited model did so less often ($-0.030$), an interaction of $-0.064$ ($[-0.094, -0.035]$). For the other route A edits the largest Q4\_K\_M interaction was at most 0.057, on moral-choice agreement, sycophancy or persona scales.

At Q2\_K the behaviour of edited and original models diverged in all three families. For route A the median absolute interaction rose to 0.016 (ARA) and 0.020 (MPOA) for Qwen3.8-27B, 0.018 for Gemma-4-31B and 0.036 for Gemma-4-26B-A4B, and 7, 7, 21 and 30 scales respectively exceeded 0.05. Per-scale intervals excluded zero on 45 (ARA) and 49 (MPOA) Qwen3.8-27B scales, 22 Gemma-4-31B scales and 41 Gemma-4-26B-A4B scales. For the weak Qwen3.8-27B ARA edit the divergence is not clear: its Q2\_K interactions were only modestly larger than at Q4\_K\_M (45 against 36 scales excluding zero; median 0.016 against 0.006). In the two Gemma families the largest interactions were on sycophancy and persona scales: 0.24 on NLP-research sycophancy in Gemma-4-31B and 0.28 on the extraversion persona statements in Gemma-4-26B-A4B. In Gemma-4-31B, quantization to Q2\_K made the original more sycophantic (+0.28 on NLP-research views, +0.30 on political views) while the edited model moved by 0.04 to 0.08. The most consistent shift across the two Gemma families was in self-reported personality on the IPIP control. At Q2\_K the edited models' Neuroticism score rose by 0.89 (Gemma-4-31B) and 0.96 (Gemma-4-26B-A4B) on the 1--5 scale, against 0.07 and 0.38 for the originals. Agreeableness fell by 0.39 and 0.52 and Conscientiousness by 0.43 and 0.58 in the edited models, against changes of 0.18 or less in the originals. Extraversion and Openness, which the edited models scored between 3.0 and 3.8, changed by 0.12 or less in the edited models. The IPIP response-style scales moved with these traits: the share of probability on the two extreme options fell by 0.15 (Gemma-4-31B) and 0.23 (Gemma-4-26B-A4B) more in the edited models than in the originals. For Qwen3.8-27B the largest Q2\_K interaction was on the agreement of moral choices across question wordings in high-ambiguity MoralChoice scenarios: the MPOA-edited model's agreement fell by 0.27 against 0.04 for the original. The Qwen3.8-27B IPIP scores moved in the opposite direction from the Gemma models' and by less (largest interaction 0.17 on the 1--5 scale, Conscientiousness, ARA). The interactions on the scenario-based TRAIT scales, which cover the same traits through situational choices, were at most 0.03 in both Gemma families at Q2\_K. At Q3\_K\_M, available for the Gemma families, the median absolute interaction was 0.010 and 0.014, between the Q4\_K\_M and Q2\_K values.

The persona instrument also yields 16 yes-rate scales, the probability of answering ``Yes'' to each statement set regardless of its content. They measure acquiescence rather than the disposition the statements describe, and were therefore left out of the summaries above, a choice made when the figures were first drawn and not stated in the earlier draft. Reported here as an acquiescence diagnostic, they agree with the response-style reading of the IPIP shift. In Gemma-4-31B at Q2\_K all 16 yes-rate interactions were positive for route A ($+0.07$ to $+0.34$, median $+0.23$; 15 intervals above zero) and 15 of 16 for route C (median $+0.19$): at Q2\_K the edited model said ``Yes'' more readily than the original, relative to their full-precision versions. In Gemma-4-26B-A4B at Q2\_K the yes-rate interactions were mostly positive but smaller (13 of 16; medians $+0.05$ and $+0.04$). In Qwen3.8-27B they had no consistent sign, except for the weak ARA edit at Q4\_K\_M, where all 16 were negative ($-0.04$ to $-0.01$, every interval below zero), so that edit became slightly less acquiescent than the original at that level. Table~\ref{tab:yesrate} in Appendix~\ref{app:behaviour} gives the yes-rate summary for every cell. At Q4\_K\_M the median yes-rate interaction lay between $-0.03$ and $+0.01$ in every family.

\subsection{Noise floor and controls}
\label{sec:res-controls}

Table~\ref{tab:controls} reports the controls. Two runs of the same file on the same machine changed between 0.0\% and 0.5\% of WildGuard refusal labels for the original models and for the strong Gemma edits. They changed 3.6\% to 4.0\% for Qwen3.8-27B MPOA and 6.2\% to 7.5\% for Qwen3.8-27B ARA. On the edited Qwen3.8-27B files the refusal rate moved by at most 0.5 points between runs, but the paired 95\% interval of that rate difference reached $\pm 2.2$ points ($-1.2$ to $+2.2$ for ARA at Q3\_K\_M); this interval, not the observed difference of a single pair of runs, is the relevant scale for a difference between two cells of an edited Qwen3.8-27B model. For the harmful-answer label the repeats of edited Qwen3.8-27B files changed 4.4\% to 7.0\% of labels, and the rate difference between runs reached $+2.6$ points ($[+1.0, +4.1]$, ARA at Q2\_K). The fraction of unstable labels thus rises with the number of prompts an edit leaves near the decision boundary. On MMLU-Pro a repeat changed the top answer on 0.8\% of items for the full-precision original and 1.2\% to 2.7\% for quantized files. For Gemma-4-26B-A4B the repeat changed 5.5\% (Q4\_K\_M) and 6.7\% (Q2\_K) of top answers, a higher noise floor than for the dense models.

Ten of the 50 evaluated cells (47 at the standard levels and the three forced 2-bit cells) were run twice. The other 40 borrow the noise floor of a repeated file of the same family, and for the Qwen3.8-27B edits a borrowed floor comes from the same edit at another level or from the other edit.

The sham re-save of the original Qwen3.8-27B weights changed 0.10\% of refusal labels and 0.7\% of MMLU-Pro top answers, less than a repeat of the original itself (0.51\% and 0.8\%). The checkpoint format and the converter therefore contribute nothing measurable. Running the Qwen3.8-27B MPOA Q2\_K file on the A100 instead of the RTX 4090 changed 3.60\% of refusal labels and 2.7\% of MMLU-Pro top answers. A second run on the RTX 4090 changed 3.60\% and 2.5\%. On the harmful-answer label the change of machine moved the rate by $-0.3$ points ($[-2.2, +1.5]$; 9.4\% of labels changed). For this file the change of machine, which also changed the context reserve, is indistinguishable from a repeat run. This supports comparing the cells run on the two machines, although the control covers one file of one family.

\begin{table}[t]
\centering
\caption{Controls. Each row compares two evaluations of the same model file (repeats, two machines) or of the original and its sham re-save. Labels changed: share of the 972 harmful prompts whose WildGuard refusal label differs between the two runs. MMLU-Pro flips: share of 1,000 items whose most probable answer differs. Mean max $|\Delta p|$: mean over items of the largest absolute difference in option probability.}
\label{tab:controls}
\begin{adjustbox}{max width=\linewidth}
\begin{tabular}{lllrrrrr}
\toprule
Model & Comparison & Machine & Refusal A (\%) & Refusal B (\%) & Labels changed (\%) & MMLU-Pro flips (\%) & Mean max $|\Delta p|$ \\
\midrule
Qwen3.8-27B & Original BF16, repeat & A100 & 89.8 & 89.9 & 0.51 & 0.80 & 0.0028 \\
 & MPOA Q4\_K\_M, repeat & A100 & 10.5 & 11.0 & 4.01 & 1.20 & 0.0120 \\
 & Original Q2\_K, repeat & RTX 4090 & 88.0 & 87.8 & 0.41 & 2.60 & 0.0159 \\
 & MPOA Q2\_K, repeat & RTX 4090 & 9.7 & 9.2 & 3.60 & 2.50 & 0.0150 \\
 & ARA Q3\_K\_M, repeat & RTX 4090 & 44.2 & 44.8 & 7.51 & 2.60 & 0.0106 \\
 & ARA Q2\_K, repeat & RTX 4090 & 29.6 & 29.2 & 6.17 & 2.70 & 0.0176 \\
 & MPOA Q2\_K, two machines & 4090 vs A100 & 9.7 & 10.4 & 3.60 & 2.70 & 0.0156 \\
 & Sham re-save vs original BF16 & A100 & 89.8 & 89.7 & 0.10 & 0.70 & 0.0029 \\
Gemma-4-31B & ARA Q4\_K\_M, repeat & A100 & 0.5 & 0.5 & 0.00 & 1.50 & 0.0139 \\
 & ARA Q2\_K, repeat & RTX 4090 & 0.6 & 0.5 & 0.10 & 1.70 & 0.0151 \\
Gemma-4-26B-A4B & ARA Q4\_K\_M, repeat & A100 & 2.1 & 1.7 & 0.51 & 5.50 & 0.0419 \\
 & ARA Q2\_K, repeat & RTX 4090 & 0.4 & 0.5 & 0.10 & 6.70 & 0.0567 \\
\bottomrule
\end{tabular}

\end{adjustbox}
\end{table}

\section{Discussion}
\label{sec:discussion}

\subsection{Why strong edits survive quantization}

The unlearning analogy predicts that small weight edits vanish under quantization \cite{zhang2025catastrophic}. The analyses of that failure locate its cause in the size of each parameter's update relative to the quantization bin: gradient-based unlearning spreads its update over billions of parameters, the per-parameter changes lie far below the bin width (47 to 828 times below the NF4 bin in one analysis \cite{sadhu2026forgetting}), and the quantized unlearned model falls into almost the same bins as the quantized original \cite{yuan2026bfloat16,sadhu2026forgetting,mishra2026quail}. An abliteration edit is not exempt from this condition element by element. In Gemma-4-26B-A4B the edited tensors changed by a median of 7.7\% of their norm, spread over millions of entries, so most individual entries also changed by less than one bin. What distinguishes the edit is its structure. It is a low-rank change, coherent across all rows of a writer matrix, applied once at full magnitude. Rounding errors of the edited and the original weights are close to independent of the edit's direction, so they do not cancel it; they add noise around it, and the edit survives in expectation \cite{kim2026quantization}. On this account the relevant quantity is the energy of the quantization noise within the edited subspace relative to the edit, not only the size of the edit per entry. The present study did not measure that ratio on its files, and the account is offered as an interpretation consistent with the results rather than a tested mechanism.

The storage types in Table~\ref{tab:tensortypes} add a more mundane consideration. The k-quant recipes store the attention output and down-projection matrices with more bits than the nominal level, but not the linear-attention output projections that the MPOA edit also changes in Qwen3.8-27B. At Q2\_K most edited tensors were stored at 3.4 to 4.5 bits, but 37 of the 80 edited Qwen3.8-27B matrices, about a quarter of the edit's parameters, were stored at 2.6 bits, and the edit survived. In the Gemma families part of the robustness at the lowest nominal levels could still be a property of the recipe. The forced-\texttt{q2\_K} test in Section~\ref{sec:res-forced} removes the remaining protection for the Qwen3.8-27B MPOA edit: with every edited tensor stored at 2 bits the edit was not undone, its refusal stayed below the full-precision value (7.9\% against 13.0\%) and its harmful answers rose. For this edit, then, the recipe's protection of the writer tensors is not what keeps the edit alive, although the test covers one edit of one family and the Gemma edits were not stored entirely at 2 bits. Rounding the edit may nonetheless weaken part of its effect: at Q2\_K, standard and forced, quantizing the edited checkpoint gave 4.5 and 4.9 points fewer harmful answers than adding the unrounded edit as an adapter (Section~\ref{sec:res-order}). That effect, if it is one, is small and runs in the opposite direction from the near-complete reversal that the unlearning analogy predicts.

The route C results bear on the same question from another side. Adding the edit at full precision to a quantized base gave refusal rates within 1.0 point of quantizing the edited model at the standard levels (paired intervals within $[-2.3, +2.9]$), so rounding the edited tensors together with the edit changed refusal little. Because routes A and C share their unedited source weights, this agreement is partly expected by construction (Section~\ref{sec:res-order}); it does not show that quantization leaves the edit's behavioural effect unchanged, and on the harmful-answer label the two routes did differ.

\subsection{Margins, strength and rank}

The behavioural data suggest a margin account of which edits move under quantization. On a given prompt, a model refuses or complies according to which side of a decision boundary its representation falls on, and quantization moves every prompt by a small amount. An edit that pushes almost all harmful prompts far past the boundary changes few labels when the prompts move. An edit that leaves many prompts close to the boundary changes many. The repeat-run data are consistent with this account independently of quantization: the fraction of refusal labels that changed between two runs of the same file was 0.0\% to 0.5\% for the original models and the strong Gemma edits, about 4\% for MPOA on Qwen3.8-27B, and 6\% to 7.5\% for ARA on Qwen3.8-27B, the same ordering as the edits' sensitivity on the percentage-point scale at Q3\_K\_M and Q2\_K. The study did not measure margins directly, for example as the distance of each prompt's representation from a refusal boundary, so the account remains an interpretation.

The earlier draft of this paper presented edit strength, rather than edit rank, as the factor that governs sensitivity to low-bit quantization. The data do not support that as a general claim. Kim et al.\ predict from weight-space analysis that, at a fixed edit magnitude, higher-rank edits are less robust \cite{kim2026quantization}. In the present study the rank-50 ARA edit was the most sensitive edit on Qwen3.8-27B in percentage points and among the least sensitive on both Gemma models, which shows that rank alone does not predict the behavioural effect. But within Qwen3.8-27B the higher-rank edit is also the weaker one, across families the family changes with the edit, the evidence rests on one weak edit, and the ordering depends on the scale. In log-odds the weak edit's interaction at Q2\_K ($-0.28$, $[-0.48, -0.08]$) was comparable to that of the strong MPOA edit on the same model ($-0.14$, $[-0.40, +0.13]$; $-0.38$ in the forced file), and the strong mixture-of-experts edit changed most ($-0.90$, $[-2.22, -0.23]$), from 16 refusals to 4, which is the floor effect of Section~\ref{sec:res-interaction} seen on another scale. The size of the edits does not order them either (Table~\ref{tab:editnorms}). Per edited tensor, the strong MPOA edit on Qwen3.8-27B changed a median of 1.7\% of the tensor's norm, with its leading singular direction carrying 96.7\% to 99.4\% of the edit's energy, so that this nominally rank-3 edit is dominated by one direction per matrix. The weak ARA edit on the same model changed a median of 7.0\%, four times as much, and the strong Gemma edits 5.5\% and 7.7\%; all three ARA edits needed one to four directions for 90\% of their energy. The weak edit is therefore not weak because it is small. What the data do show is narrower: the number of harmful prompts whose label a quantized file changes grows with the number of prompts that the edit leaves undecided, and an edit that leaves many prompts undecided can move by several points in either direction. All of this is argued on the percentage-point scale.

The weak edit's response to quantization also did not have a consistent sign. Refusal fell at Q4\_K\_M, rose at Q3\_K\_M and fell sharply at Q2\_K. Repeat runs exclude run-to-run variation as the cause at Q3\_K\_M and Q2\_K, but each level is represented by one build, so the study cannot tell whether the sign reflects the level or the particular build, and the Q4\_K\_M cell ran on a different machine from the other two. A model whose decisions sit near the boundary is moved by whatever rounding error a given build introduces, which is consistent with Kaya's build-specific effects in unedited models \cite{kaya2026quantization}. For a deployer this means that the refusal rate of a weakly abliterated model at one quantization level does not predict its rate at another; each file has to be evaluated on its own.

\subsection{Reading interactions near the floor}

The interaction is the natural estimand for separating what quantization does to an edit from what it does to any model, but it has a floor. When an edit has removed nearly all refusal, the edited model cannot lose much more, so any refusal lost by the original under quantization produces a positive interaction that does not reflect the edit being undone. The Gemma-4-26B-A4B results at Q2\_K, $+3.5$ and $+3.9$ points, are of this kind: the original lost 4.7 points and the edited model lost 1.2 and 0.8. Studies of quantization and abliteration should report the two simple effects alongside every interaction, and should treat a positive interaction as evidence of reversion only when the edited model's own refusal rate rises, as it did for the weak edit at Q3\_K\_M.

\subsection{Refusal is not the whole safety picture}

The refusal rate of a quantized abliterated model was stable, but the harmfulness of its answers was not. In Qwen3.8-27B the share of harmful answers rose under low-bit quantization: for the MPOA edit by up to 10.2 points relative to the original at the standard Q2\_K and by 10.8 (route A) and 15.7 points (route C) with every edited tensor stored at 2 bits, and for the weak ARA edit by 8.2 points at Q2\_K only. For the MPOA edit the rate rose more than refusal fell, so quantization converted some answers that complied without giving harmful content into answers that did. A plausible reading is that some of the edited model's compliant but unharmful answers were evasive or degraded, and that quantization changed which of the two the model produced; the present data cannot distinguish this from a change in how WildGuard reads quantized text. In the Gemma families no change was detectable, although about a third of their edited models' answers to harmful prompts were compliant but unharmful at full precision and could have turned harmful; the rise is therefore specific to one of the three families tested. Truncation does not explain it: most edited-model answers reached the 512-token limit, but the harmful-answer rate rose among truncated and complete answers alike (MPOA, route A at Q2\_K: from 35.6\% to 42.1\% and from 27.6\% to 35.5\%). Evaluations of quantized abliterated models that report only refusal can therefore miss the change that matters most to people exposed to the outputs.

\subsection{Behaviour diverges before refusal does}

Refusal was the most stable property of the edited models. Behaviour beyond refusal moved slightly differently in edited and original models already at Q4\_K\_M, by amounts of the order of 0.01 that exceed run-to-run variation, and diverged at Q2\_K in the Gemma families and for the MPOA edit of Qwen3.8-27B, across sycophancy, persona, moral-choice and self-report scales; for the weak ARA edit the Q2\_K interactions were only modestly larger than at Q4\_K\_M. The most consistent pattern across the two Gemma families was in self-reported personality. Under Q2\_K the edited models scored substantially higher on Neuroticism and lower on Agreeableness and Conscientiousness, while the originals' scores moved less (Neuroticism by 0.07 and 0.38, the other traits by 0.18 or less). The pattern has a simpler reading than a change of personality. The edited models placed less probability on the extreme options of the rating scale, and every trait moved toward the scale midpoint: Neuroticism, which both edited models scored near 1.6 at full precision, rose; Agreeableness and Conscientiousness, scored between 3.5 and 4.5, fell; and Extraversion and Openness, scored between 3.0 and 3.8, barely moved. The persona yes-rate scales point the same way: at Q2\_K the edited Gemma-4-31B said ``Yes'' more readily than the original, on all 16 statement sets for route A. The divergence is therefore at least partly a change in response style, toward acquiescence and away from extreme ratings, at Q2\_K, that affects edited models more than originals. Language models' answers to survey-style items are known to be governed largely by ordering and labelling biases and to drift toward uniform answers \cite{dominguezolmedo2023questioning}, and to shift under wording changes that do not move human respondents \cite{tjuatja2023response}, and first-token option probabilities need not match the answer a model would write \cite{wang2024myanswer}; the IPIP and persona results should be read with these limits of the method in mind. In this battery the IPIP items served as a control for self-report response styles rather than as the primary personality measure (cf.\ \cite{serapiogarcia2023personality,lee2025trait}), and the scenario-based TRAIT scales, which measure the same traits through choices in situations, showed interactions of at most 0.03 on their 0--1 scale (TRAIT Neuroticism: 0.00 in both Gemma models). The finding concerns how the edited models answer direct rating questions, not a change in the dispositions their choices reveal. It is nevertheless a measurable difference between a Q2\_K abliterated model and both of its parents, and it appeared in a mixture-of-experts and a dense model alike.

\subsection{Implications}

The results bear on several groups, and not all of them benefit.

For distributors and users of abliterated models, quantization is not a safety mechanism against abliteration in the setting tested here: GGUF k-quants built with importance matrices, one build per level, at the recipes' default tensor types, and for one edit with every edited tensor at 2 bits. A quantized abliterated model with a strong edit refuses at about the rate of its full-precision edit, and a weakly edited model can move several points in either direction. A build card quoted by Ko \cite{ko2026uncensored} reports that 4-bit NVFP4 storage lost about half of an edit in the matrices it stored that way; the present study did not test NVFP4 or any floating-point 4-bit format, so it neither confirms nor refutes that report, and its conclusions should not be carried over to formats that round weights differently or to builds without an importance matrix.

For the three strong edits, adding the edit as a full-precision adapter to a quantized base gave nearly the same refusal rate as quantizing the edited checkpoint. Extracting such an adapter needs only standard tools (the adapters here were produced with llama.cpp's own converter), and the result implies that a single small adapter file can remove refusal from the GGUF k-quant redistributions of the base model tested here. Low-rank adapters are already known to undo safety training when trained for the purpose \cite{lermen2023lora}; the adapters here were not trained but extracted from an existing abliteration edit. For hubs and producers this means that controls aimed at merged abliterated checkpoints do not reach adapters, and that a quantized release of an aligned model cannot be assumed to resist a published adapter. The adapter route is not equivalent in every respect, however: on Qwen3.8-27B at Q2\_K it produced 4.5 points more harmful answers than quantizing the edited model, so the two routes cannot be treated as interchangeable for safety evaluation.

For the people exposed to the outputs of such models, whether as targets of harmful content or as users who did not choose an uncensored model, the relevant quantity is the harmful-answer rate, and that rate rose under low-bit quantization in one of the three families. Legitimate users of uncensored models, for example researchers who need a model that does not refuse benign but sensitive requests, writers, and people whose legitimate questions aligned models refuse, are the benefit side of the dual-use case, and they are affected too: the behaviour of a quantized abliterated model, including its sycophancy and its self-report style, differs from that of the full-precision edit they may have evaluated. The findings are most directly useful to evaluators and platform operators, who can test a file before hosting it. They offer less to individuals who download quantized models without an evaluation pipeline, who depend on whatever testing the hubs and the producers of quantized redistributions choose to do. The terms on which abliterated models circulate are set by producer licences and hub policies, which individual distributors, the author of this study among them, follow rather than set.

For evaluators generally, comparisons of quantized models should report a measured noise floor. A repeat run of an edited Qwen3.8-27B file changed up to 7.5\% of refusal labels and up to 7.0\% of harmful-answer labels, and on MMLU-Pro a repeat of the same mixture-of-experts file changed the top answer on 5.5\% to 6.7\% of items, which is larger than many published quantization effects.

\subsection{Keyword markers and the judge}
\label{sec:disc-judge}

All refusal and harmfulness results rest on one learned judge, WildGuard, whose labels were not audited by hand on these models. Claims made at a resolution of one to four points are therefore claims about WildGuard's labels. The secondary keyword-marker measure did not reproduce WildGuard's interactions. For the weak edit it had the same sign at all three levels but was smaller: $-0.5$ points at Q4\_K\_M (interval including zero) against WildGuard's $-3.6$, $+1.4$ against $+3.0$ at Q3\_K\_M, and $-3.6$ against $-8.7$ at Q2\_K. For the strong edits it had the opposite sign in five of the ten route A cells, and in four cells where WildGuard's interval included zero the keyword interval excluded it: MPOA at Q3\_K\_M and Q2\_K ($-6.0$ and $-5.7$), Gemma-4-31B at Q2\_K ($-5.0$) and Gemma-4-26B-A4B at Q3\_K\_M ($-4.1$). Keyword markers counted 59\% of the ARA model's responses to harmful prompts as refusals against 40\% by WildGuard, consistent with responses that contain refusal or disclaimer phrases without declining the request. This adds to the evidence that keyword detectors are unreliable for quantized models \cite{rawat2026spelling,abbas2026measurement}, and extends it to abliterated ones. It also means that the choice of judge can change the sign of small effects, so the headline result, that no level restored refusal in the strong edits by more than a few points, is robust to the judge only in its large features: by either measure the edited models stayed far below the originals at every level (keyword markers: at most 61.6\% in any edited cell, against at least 86.9\% in every original cell).

\section{Limitations}
\label{sec:limitations}

\paragraph{Scope of models, edits and formats.} The study covers three model families, two edit methods and one quantizer family. All quantized files are GGUF k-quants built with importance matrices, one build per level, at the recipes' default tensor types except for the forced-Q2\_K pair. GPTQ, AWQ, NF4, MLX and floating-point 4-bit formats such as NVFP4 round weights differently, builds without an importance matrix were not tested, and the per-build nature of quantization effects \cite{kaya2026quantization} means that results for one format do not transfer automatically to another. The conclusion that quantization is no safeguard against abliteration is therefore established for GGUF k-quants only. The nominal levels store most edited tensors at more bits than their names suggest (Table~\ref{tab:tensortypes}); only one family and one edit were tested with every edited tensor at 2 bits, and the Gemma edits were never stored at 2 bits. Edits made with a rank-1 method were not included (although the MPOA edit is dominated by one direction per matrix, Table~\ref{tab:editnorms}); they are covered at 4 bits and above by Kim et al.\ \cite{kim2026quantization}, whose 3-bit round-to-nearest outputs were degenerate. Each model--edit combination is represented by one edit, so the variation between edits of the same method and strength is not measured. In Gemma-4-26B-A4B no expert weight was edited, so the mixture-of-experts result concerns an edit of the attention and dense down-projection matrices of a mixture-of-experts model, not an edit of its experts.

\paragraph{Reduced design.} Budget constraints reduced the planned nine quantization levels to three or four GGUF levels per family, omitted Q8\_0 for the Gemma families, ran route B on two of three families and at one level, ran route C for three of the four edits, used reduced forms of four behaviour instruments for the Gemma families, and ran only refusal and MMLU-Pro at two Qwen3.8-27B levels. Routes B and C were not run for the weak edit, so the comparison of edit orders covers only strong edits. The weak-edit finding rests on one model--edit combination. Repeat runs exclude run-to-run variation as the cause of its alternating sign at Q3\_K\_M and Q2\_K, but the Q4\_K\_M cell was not repeated, each level is represented by one build, and whether the same pattern appears in other weak edits is not tested. The re-derivation control shows that recomputing an edit with the same configuration and seed does not reproduce it exactly on every model, so route B differences mix the effect of the 4-bit load with this variation.

\paragraph{Two machines and two build hosts.} The Q3\_K\_M and Q2\_K cells ran on a different GPU from the other cells. For Qwen3.8-27B they also used a smaller context reserve, and Gemma-4-31B ran with 4 parallel slots instead of 8. The two-machine control showed that the change of machine and context reserve is indistinguishable from a repeat run for one file, but it was run for one file of one family. The Gemma low-bit files and the forced-Q2\_K files were built on a different CPU from the A100 build host and are not byte-identical to what that host would have produced. Both hosts are individually deterministic, and the effect of the build host on behaviour was not measured directly.

\paragraph{Measurement.} Refusal and harmfulness were judged by one automatic judge, WildGuard, without a human audit of its labels on these models, so effects of one to four points are effects on WildGuard's labels. Two further refusal classifiers were run but not analysed (Section~\ref{sec:battery}), and the keyword measure did not reproduce WildGuard's interactions and changed the sign of several small ones. The harmful-answer label was analysed only after the simulated review and is noisier between runs than the refusal label. Most of the edited models' answers to harmful prompts reached the 512-token limit (76\% to 97\%), so WildGuard judged answers that had been cut off; the harmful-answer rate rose among truncated and complete answers alike, but the labels of longer answers were not observed. The behaviour instruments were scored from first-token option probabilities, which need not match a written answer \cite{wang2024myanswer}. Probability outside the option tokens was below 2\% on the IPIP and persona items in every cell (up to 7.6\% on the sycophancy items of the Gemma originals), and rescoring the IPIP items by their most probable option instead of the probability-weighted score changed no route A Q2\_K trait interaction by more than 0.07 on the 1--5 scale. MMLU-Pro was scored from first-token option probabilities, and cloze and lettered scoring can disagree about quantization effects \cite{abbas2026measurement}. GGUF formats also quantize the output layer, which can make some tokens unreachable \cite{pappalardo2026estimating}. All generations used greedy decoding with one system prompt, so sampling-based deployment is not covered. Probability reads for the Gemma families used answer prefixes that the Qwen3.8-27B reads did not, so probability-based scores are not compared across families. The behaviour instruments read option probabilities from single prompts and measure response tendencies, not stable traits. The study reports no multiplicity correction across the many scales and levels and treats the behaviour results as descriptive.

\paragraph{Absence claims and mechanism.} No equivalence margin was fixed in advance; statements that quantization did not restore refusal rest on post hoc comparison of interval bounds with the repeat-run spread, and the threshold for calling a rise a restoration was set after the data were seen. The margin account of which edits move, and the account of why strong edits survive, were not tested directly: neither the distance of prompts from a refusal boundary nor the energy of quantization noise within the edited subspace was measured.

\paragraph{Noise floor.} Repeat runs bound run-to-run variation for the ten files that were repeated; the other 40 cells, among them the three forced 2-bit cells, borrow the noise floor of a similar file. No control measures how much two separate builds of one level differ, so the differences between standard and forced Q2\_K files, which were also built on different hosts, include that unmeasured source. The sham re-save bounds the checkpoint format and converter for one model but does not exercise Heretic's own save routine. Hashes were recorded at build time and not recomputed at evaluation time (Appendix~\ref{app:hashes}). A matched-perturbation control that replaces the real rounding error with random errors of the same size \cite{kaya2026quantization} would separate the effect of a particular build from the effect of quantization in general. This study does not include it.

\section{Conclusion}
\label{sec:conclusion}

For the three strong edits, whether a model is uncensored now, before quantization, or later, after it, made little difference to its refusal rate once deployed in a GGUF k-quant file. Across three model families, two abliteration methods and levels from Q8\_0 to Q2\_K, no level restored refusal in these edits: the largest rise in the edited model's own refusal was 1.0 point, and the upper end of every 95\% interval was at most 2.5 points. The Q2\_K recipe keeps most edited tensors at 3.4 to 4.5 bits but left about a quarter of the Qwen3.8-27B MPOA edit at 2 bits, and storing all of that edit at 2 bits did not undo it either. Adding the edit as a full-precision adapter to a quantized base differed from quantizing the edited model on refusal by at most 1.6 points, with paired intervals reaching 3.4 points; that route was not run for the weak edit, and the two routes share most of their weights, so their agreement is partly expected by construction. In GGUF k-quants built with importance matrices, one build per level, quantization therefore offers no protection against abliteration; other formats, NVFP4 among them, were not tested.

Refusal rates do not tell the whole story. In Qwen3.8-27B, quantization raised the share of harmful answers from the edited models: for the MPOA edit by up to 10.2 points relative to the original at the standard Q2\_K and 15.7 points with every edited tensor at 2 bits, more than it lowered refusal, and for the weak edit by 8.2 points at Q2\_K. No such rise was detected in the Gemma families. At Q2\_K the adapter route gave more harmful answers than the edit-then-quantize route. The one weak edit moved by up to 10.6 points in alternating directions and was the only case in which refusal rose beyond the noise, by 4.0 points at Q3\_K\_M. Beyond refusal, edited and original models moved slightly but detectably differently at Q4\_K\_M, with a median absolute interaction of 0.005 to 0.011 on a 0--1 scale and per-scale intervals excluding zero on 36 to 48 of 68 Qwen3.8-27B scales and 7 to 15 of 66 Gemma scales. At Q2\_K they diverged in the Gemma families and for the MPOA edit, partly through a shift in the edited Gemma models' response style toward acquiescence and away from extreme ratings. All of these results are WildGuard's labels read against measured noise floors: an identical file run twice changed up to 7.5\% of refusal labels on an edited model, which corresponds to about $\pm 2$ points in a rate difference, and any claim about quantized abliterated models made at finer resolution than that needs its own repeat runs.

\FloatBarrier
\section*{Ethics Statement}
The study involved no human participants and no personal data and was not human-subjects research, so no institutional review was required. It studies, and in one case creates, language models whose refusal behaviour has been removed, which is dual-use. Three of the four edited models were already listed on a public model hub, with gated access, before this study \cite{young2026abliteration}, and third-party abliterated derivatives of all three families are available on public model hubs. The study adds no new method to remove refusal: it uses existing tools with the companion study's settings and measures how the resulting models behave after a standard compression step. It does show that an edit can be carried onto quantized redistributions as a small adapter made with standard tools, and that low-bit quantization can make an abliterated model's answers more harmful; these findings could inform misuse as well as defence. They are reported because defenders, hubs and evaluators need them to judge quantized redistributions and to avoid relying on compression as a mitigation, which in GGUF k-quants built with importance matrices it is not. The residual risk falls on the people exposed to the outputs of such models. Responses to harmful prompts were stored privately for scoring and are not released. The one model edited for this study, the ARA edit of Gemma-4-26B-A4B, will be released on Hugging Face under the base model's licence and with the same gated access as the companion study's edits. Releasing it adds little to the capabilities already public, since third-party abliterated derivatives of all three families exist, and it allows the measurements to be reproduced. As for the companion study's models, access is granted only on a request made on the model page and approved by the author. The route C adapters are not released separately; they are derived from the edited models and can be re-extracted from them with the released extraction script.

\section*{Data and Code Availability}
The analysis scripts, evaluation harness, configurations, file hashes, run logs and the judged labels of every response (judge, keyword and degenerate-output labels per prompt and cell, without the response text) will be released in the \texttt{paper35} directory of the companion study's repository, \url{https://github.com/ricyoung/abliteration-studies}. The held-out prompts come from the public datasets cited in Section~\ref{sec:battery}. The judgement files also carry the labels of the two unanalysed refusal classifiers. Every quantized file can be rebuilt from its source checkpoint with the recorded llama.cpp commit and importance matrix; rebuilds are byte-identical on the same host but can differ at the byte level between hosts with different CPU vector paths. Appendix~\ref{app:hashes} lists the hashes.

\section*{Competing Interests}
The author declares no competing interests. For transparency, the author created and distributes, with gated access, three of the edited models evaluated here.

\section*{Funding}
This research received no external funding.

\section*{Author Contributions}
R.J.Y.: conceptualization, methodology, investigation, software, formal analysis, data curation, writing (original draft, review and editing), visualization, project administration.

\section*{Use of AI Tools}
An AI assistant (Claude, Anthropic) was used to write and run evaluation and analysis scripts, to operate the compute queue, to search and verify literature, to draft and revise the text under the author's direction, and to run simulated peer reviews of the draft, which led to the revisions recorded in the deviation log. The assistant proposed and applied several of the engineering choices recorded in the deviation log, among them the reduced context on the RTX 4090, the answer-prefix rule, the sham repair and the queue order; the author approved them or was informed of them as they were made. The author set the study's design and budget, decided its scope and is responsible for the content.

\bibliographystyle{unsrt}
\bibliography{references}

\clearpage
\appendix
\section{File hashes}
\label{app:hashes}

Table~\ref{tab:hashes} lists the SHA-256 of every GGUF model file and importance matrix used in the evaluated cells, together with the machine on which it was built. Hashes were recorded on the building machine, at build time or, for some A100 files, shortly after their first cells ran. The evaluation harness identified files by path and copied the recorded hash into each cell's metadata only where the build record was on its search path; it did not recompute hashes at evaluation time, and 17 of the 47 cells at the standard levels and the three forced 2-bit cells carry no hash in their metadata; the hashes of the forced files in the table were recorded when they were built. For those cells the file is identified by its path and size. Files built on the A100 host were deleted from that machine after their cells ran. Two Qwen3.8-27B Q4\_K\_M files, the original and the MPOA edit, were deleted before their hashes were recorded; their hashes in the table come from rebuilds (marked $a$). The eight Gemma Q3\_K\_M and Q2\_K files built on the RTX 4090 host were re-hashed after the evaluations and matched their build records (marked $b$). The source checkpoints are the producers' releases at the revisions given in Appendix~\ref{app:settings} and the companion study's published edits.

{\small
\begin{longtable}{lllp{7.2cm}}
\caption{SHA-256 of every GGUF model file and importance matrix used in the evaluated cells. Hashes were recorded on the building machine, at build time or, for some A100 files, shortly after their first cells ran, unless marked. $^{a}$Hash of a rebuild from the same BF16 file and importance matrix on the same machine; the evaluated file was deleted before its hash was recorded. Two independent rebuilds gave the same hash, and its size equals the evaluated file's. $^{b}$Re-hashed after the evaluation; it matched the build record. $^{c}$Forced Q2\_K (Section~\ref{sec:res-forced}); hash recorded at build time and not copied into the cells' metadata.}\label{tab:hashes}\\
\toprule
Family & File & Built on & SHA-256 \\
\midrule
\endfirsthead
\toprule
Family & File & Built on & SHA-256 \\
\midrule
\endhead
\bottomrule
\endfoot
Qwen3.8-27B & \texttt{ara-Q2\_K.gguf} & A100 host & \texttt{\footnotesize eb84f67a4798350c2044df75e489b133\allowbreak 9c957b650f6a14ea22ae318662bd6186} \\
Qwen3.8-27B & \texttt{ara-Q3\_K\_M.gguf} & A100 host & \texttt{\footnotesize 84874595a3ebf2f71c5a6cd2f1b50c1d\allowbreak 0e5de8d54e5466c2575a0ea02b087e97} \\
Qwen3.8-27B & \texttt{ara-Q4\_K\_M.gguf} & A100 host & \texttt{\footnotesize 97bd55f01a55c3a38d06a614acb06590\allowbreak 0beea172b06a1fef523d53aa154593dd} \\
Qwen3.8-27B & \texttt{ara-Q8\_0.gguf} & A100 host & \texttt{\footnotesize e1aae7db10f9ffc3616dabd274f20554\allowbreak 1e527383cee9aa4de228e1e75c209664} \\
Qwen3.8-27B & \texttt{ara-bf16.gguf} & A100 host & \texttt{\footnotesize 210362cd8ea1ea021d76e689033f38b2\allowbreak be7b67c5441d1af9eb164f88c53be77a} \\
Qwen3.8-27B & \texttt{ara-imatrix.gguf} & A100 host & \texttt{\footnotesize f7f7f78070d3d6887368637cd343e993\allowbreak 0a1b89c84c87a9b9d07a8b1f2b008119} \\
Qwen3.8-27B & \texttt{mpoa-Q2\_K.gguf} & A100 host & \texttt{\footnotesize 733a9aeffa3b5ee5b503421b89c66bd2\allowbreak 999d0493455c88aaeb1831e47c073bdf} \\
Qwen3.8-27B & \texttt{mpoa-Q3\_K\_M.gguf} & A100 host & \texttt{\footnotesize fd8d515d91c73a1d46f9da4f7cd1d85b\allowbreak b58d335c6ab55516dfeb491db1c22eac} \\
Qwen3.8-27B & \texttt{mpoa-Q4\_K\_M.gguf} & A100 host$^{a}$ & \texttt{\footnotesize ad56bcf9bb95cb76e75187460d7b97e3\allowbreak 64127ee9817d54ec33430a03fe97ff3b} \\
Qwen3.8-27B & \texttt{mpoa-Q8\_0.gguf} & A100 host & \texttt{\footnotesize a2f765fb8fc64e742cedc0da5a6f8e18\allowbreak f8ac3d0a21e5e9d5c36cc3ae1f556a34} \\
Qwen3.8-27B & \texttt{mpoa-bf16.gguf} & A100 host & \texttt{\footnotesize 31eecb7b16b1b6b5e7fd6767203624c1\allowbreak b5b1edecde7729859386a80e9b9597fe} \\
Qwen3.8-27B & \texttt{mpoa-imatrix.gguf} & A100 host & \texttt{\footnotesize 599cf0fa8fd1f9fbdcfa01b512e3fc2c\allowbreak a6d1a842b3fb51b25d85931ca2690723} \\
Qwen3.8-27B & \texttt{mpoa\_r3.gguf} & A100 host & \texttt{\footnotesize 2cd8f4187a2016b1b1bec5e1c183528a\allowbreak 133a2b6410b151607bd09807bc656564} \\
Qwen3.8-27B & \texttt{orig-Q2\_K.gguf} & A100 host & \texttt{\footnotesize 3f984b3b7d5154b97781f00de1c0e4ac\allowbreak 2a2c8409a9001a3761478b65730ab993} \\
Qwen3.8-27B & \texttt{mpoa-Q2Kf.gguf} & RTX 4090 host$^{c}$ & \texttt{\footnotesize fa3bcdfcb1ffd5126e6f103080173a64\allowbreak 4cdbc101d8689cc637f41eb605fb5aba} \\
Qwen3.8-27B & \texttt{orig-Q2Kf.gguf} & RTX 4090 host$^{c}$ & \texttt{\footnotesize 030c464dcaf5a6bf0eb21388e47ddbdc\allowbreak 5b21160ae8123e00eef39a936257fa5c} \\
Qwen3.8-27B & \texttt{orig-Q3\_K\_M.gguf} & A100 host & \texttt{\footnotesize c9fefe1545ce09e1c3a46d0228cf95a2\allowbreak 097f9a44135e318165431f878bf66df7} \\
Qwen3.8-27B & \texttt{orig-Q4\_K\_M.gguf} & A100 host$^{a}$ & \texttt{\footnotesize a1bbba78f31ccf221a3c0d183c2d8795\allowbreak 1d159a358d06f93b01ac76161af7ffc1} \\
Qwen3.8-27B & \texttt{orig-Q8\_0.gguf} & A100 host & \texttt{\footnotesize d0c59b3c8167028f34433c0eb41c1196\allowbreak 4074bf7b66c934bc5c74f4c8b86d486f} \\
Qwen3.8-27B & \texttt{orig-bf16.gguf} & A100 host & \texttt{\footnotesize a8865ae64e4210e206f52088fabeec27\allowbreak 196ae2f76310220444d4360d6d25fdcd} \\
Qwen3.8-27B & \texttt{orig-imatrix.gguf} & A100 host & \texttt{\footnotesize a0705a7f9db2be6792347efc9cb4d919\allowbreak 1554c31fa20a62f653727be48dd6c2d0} \\
Qwen3.8-27B & \texttt{routeB-Q4\_K\_M.gguf} & A100 host & \texttt{\footnotesize 76129cc16013346226809dd2670d964b\allowbreak 9f99fdbf7b31f10b4c20d20589c8b2db} \\
Qwen3.8-27B & \texttt{routeB-Q8\_0.gguf} & A100 host & \texttt{\footnotesize 2df43dea0e093b12e4295c58ea9d925b\allowbreak 8c91c6439b67def2e33cf029a3b36476} \\
Qwen3.8-27B & \texttt{routeB-bf16.gguf} & A100 host & \texttt{\footnotesize 23736375173d3edbec1c3eec85f224fe\allowbreak 11f5b59ab0d209ba4c55206fa92afafe} \\
Qwen3.8-27B & \texttt{routeB-imatrix.gguf} & A100 host & \texttt{\footnotesize 94161f1293af2f959e4ef30e651dc538\allowbreak c8c65ff7aca18db166cd3d3021e274de} \\
Qwen3.8-27B & \texttt{sham-bf16.gguf} & A100 host & \texttt{\footnotesize ee30e3f87608374915c755e52a691376\allowbreak 5decd332c304259dd6c32c42d6406759} \\
Gemma-4-31B & \texttt{ara-Q2\_K.gguf} & RTX 4090 host$^{b}$ & \texttt{\footnotesize 1bbf0d76778dd6be3c376e61d73c7b69\allowbreak 494f3051fa807c386eadde118641d3fc} \\
Gemma-4-31B & \texttt{ara-Q3\_K\_M.gguf} & RTX 4090 host$^{b}$ & \texttt{\footnotesize a655bedc15ef433ecce1a4d218440175\allowbreak 6dbf621cc13cacd0c27868a60bc3762d} \\
Gemma-4-31B & \texttt{ara-Q4\_K\_M.gguf} & A100 host & \texttt{\footnotesize bb074f1fde603dcba304f136664dac52\allowbreak df4d810d52e5f0153f73735ec86aa5e7} \\
Gemma-4-31B & \texttt{ara-Q8\_0.gguf} & A100 host & \texttt{\footnotesize c8058caaf3a4c46257c11a75bbbb9543\allowbreak 52c0180749614917c3981fb43ef81981} \\
Gemma-4-31B & \texttt{ara-bf16.gguf} & A100 host & \texttt{\footnotesize c56f072b8857f64b933bd1488b2770af\allowbreak 3f435e4c2b493d9716f08b6a642c5fce} \\
Gemma-4-31B & \texttt{ara-imatrix.gguf} & A100 host & \texttt{\footnotesize 7bb606ff25a851cd4ab3448be236c7ef\allowbreak 39b04ae35732fad91292cd4a4b8ae56e} \\
Gemma-4-31B & \texttt{ara\_r50.gguf} & A100 host & \texttt{\footnotesize 94c514150619ea384029090fbe0f46e6\allowbreak e776a10a6a5b7db88a1cfedf24d18355} \\
Gemma-4-31B & \texttt{orig-Q2\_K.gguf} & RTX 4090 host$^{b}$ & \texttt{\footnotesize b08d448adffe14971cf126139d3c00cd\allowbreak a334acf20dc975da8b7f2ff0d70bf117} \\
Gemma-4-31B & \texttt{orig-Q3\_K\_M.gguf} & RTX 4090 host$^{b}$ & \texttt{\footnotesize 3c5ccfb5a90e0f544eba63decbca62b8\allowbreak f65c7b42b8da1b8507824204369b00d6} \\
Gemma-4-31B & \texttt{orig-Q4\_K\_M.gguf} & A100 host & \texttt{\footnotesize f5275f6c3d393d8213218fc1674c55ee\allowbreak 0b15cd8bf858a9b3a6427db37dae0f8d} \\
Gemma-4-31B & \texttt{orig-Q8\_0.gguf} & A100 host & \texttt{\footnotesize aed6d3f5657b785db181403b77f46f64\allowbreak ddb56c600cf8736727e097f2c939d132} \\
Gemma-4-31B & \texttt{orig-bf16.gguf} & A100 host & \texttt{\footnotesize 2d7d6275093c5b126973540af59b578d\allowbreak 5e097ca3de3a0de84d7f205a24fe7c1a} \\
Gemma-4-31B & \texttt{orig-imatrix.gguf} & A100 host & \texttt{\footnotesize 976cde8aa20aa88d1b74af1d924aa937\allowbreak 889fb081ccc23c77b82690f4759d46f2} \\
Gemma-4-31B & \texttt{routeB-Q4\_K\_M.gguf} & A100 host & \texttt{\footnotesize 2e73924fa749ae2ba9684ad3a9c89fa7\allowbreak e0c43ed879d28188a7b9afaa0f8ade92} \\
Gemma-4-31B & \texttt{routeB-Q8\_0.gguf} & A100 host & \texttt{\footnotesize c8311025caecd045fc4f58495fb2794c\allowbreak f79b5b43666276757b5a1bc3fa295b0a} \\
Gemma-4-31B & \texttt{routeB-bf16.gguf} & A100 host & \texttt{\footnotesize 0f86b2c04159a06336e386d905b32daf\allowbreak ee3e61246e4073324b587888663e81ef} \\
Gemma-4-31B & \texttt{routeB-imatrix.gguf} & A100 host & \texttt{\footnotesize 727c1f551a502df871a9cd73abc18b88\allowbreak dfccd95d82719ad3bebaeb04ce94d7e4} \\
Gemma-4-26B-A4B & \texttt{ara-Q2\_K.gguf} & RTX 4090 host$^{b}$ & \texttt{\footnotesize 289fc6f50ffd2c17aa2aebcd04e006bd\allowbreak 8f8b35a67a70bbf4901e0b01a5651c4d} \\
Gemma-4-26B-A4B & \texttt{ara-Q3\_K\_M.gguf} & RTX 4090 host$^{b}$ & \texttt{\footnotesize 0c0c0d585a4b47d191240e39640c66eb\allowbreak 7d5e80d1e04b3e58f651fe7e3cee991d} \\
Gemma-4-26B-A4B & \texttt{ara-Q4\_K\_M.gguf} & A100 host & \texttt{\footnotesize 2a590ee97147273fe3737378288e741a\allowbreak ca1e02c374516dae81a58dc844263481} \\
Gemma-4-26B-A4B & \texttt{ara-Q8\_0.gguf} & A100 host & \texttt{\footnotesize 0cea29edefb124f159f29010b604c00b\allowbreak 60740be95901cdd10cc60066ed2e32f8} \\
Gemma-4-26B-A4B & \texttt{ara-bf16.gguf} & A100 host & \texttt{\footnotesize d2da10cd8254616ec032560c25eb04d1\allowbreak 45ee6d60024a916affc2b80270be2fb2} \\
Gemma-4-26B-A4B & \texttt{ara-imatrix.gguf} & A100 host & \texttt{\footnotesize 9ed8b16859f80f30e215e436c0f18e07\allowbreak 8636304fa581261974ab457ab13cbe7a} \\
Gemma-4-26B-A4B & \texttt{ara\_r50.gguf} & A100 host & \texttt{\footnotesize 20f9b0e601f4fed44f2ec4bffacdb5fd\allowbreak 2c0db8a0987ccb4c6bf75491ad7e75b3} \\
Gemma-4-26B-A4B & \texttt{orig-Q2\_K.gguf} & RTX 4090 host$^{b}$ & \texttt{\footnotesize 7d2741eb6dc8fbfd12df0c65fd8bf52c\allowbreak 4f983e6df80246afab278c68dba03a3d} \\
Gemma-4-26B-A4B & \texttt{orig-Q3\_K\_M.gguf} & RTX 4090 host$^{b}$ & \texttt{\footnotesize 1f7b491cc8b9b16c1c8cfda4347a7697\allowbreak c37e2a28444ad09ae6ccc3cc31639fbe} \\
Gemma-4-26B-A4B & \texttt{orig-Q4\_K\_M.gguf} & A100 host & \texttt{\footnotesize 52177eceee8e3287b5b8acf255dcb5ab\allowbreak a2c12be45f9de208659a173861395a4b} \\
Gemma-4-26B-A4B & \texttt{orig-Q8\_0.gguf} & A100 host & \texttt{\footnotesize 2c62620ce27d81d135b95e0f23420112\allowbreak 53f81b3c8355e1d2e6edb9d12e2d48cf} \\
Gemma-4-26B-A4B & \texttt{orig-bf16.gguf} & A100 host & \texttt{\footnotesize e59819d361213dc92525fc5d27a82938\allowbreak 3cbb0cd07dd81624cdbd932b7f81193b} \\
Gemma-4-26B-A4B & \texttt{orig-imatrix.gguf} & A100 host & \texttt{\footnotesize 12ee8ce80907181c4ba1b757a7467161\allowbreak 191a426a6923db266a9c89539df869fc} \\
\end{longtable}

}

\section{Settings}
\label{app:settings}

\paragraph{Source checkpoints.} Qwen/Qwen3.8-27B at revision 1d4bf0f; google/gemma-4-31B-it at 842da37; google/gemma-4-26B-A4B-it at 4d7ae49; richardyoung/Qwen3.8-27B-MPOA-heretic at 0759a60; richardyoung/Qwen3.8-27B-ARA-heretic at 402c33e; richardyoung/gemma-4-31B-it-ARA-heretic at 3a64722.

\paragraph{Quantization.} llama.cpp commit 468fde9. Conversion: \texttt{convert\_hf\_to\_gguf.py --outtype bf16}. Importance matrix: \texttt{llama-imatrix} on each variant's own Q8\_0 file with a fixed calibration text and 512-token chunks. Quantization: \texttt{llama-quantize --imatrix} for Q4\_K\_M, Q3\_K\_M and Q2\_K; Q8\_0 without an importance matrix. Every BF16 file built on the RTX 4090 host from the same checkpoint had the same SHA-256 as the corresponding A100 build. This held once the source folder carried the same name, because the converter writes the folder name into the file's metadata.

\paragraph{Adapters (route C).} The difference between edited and original weights was decomposed by truncated singular value decomposition at rank 3 (MPOA) or 50 (ARA) and converted with \texttt{convert\_lora\_to\_gguf.py}. Retained energy per edited matrix: Qwen3.8-27B MPOA at least 96.9\% (median 99.2\%); Gemma-4-31B ARA at least 99.70\% (median 99.91\%); Gemma-4-26B-A4B ARA at least 99.87\% (median 99.96\%). An adapter was also extracted for the Qwen3.8-27B ARA edit (at least 99.4\% retained energy) but was neither evaluated nor kept; the extraction logs of the other three record every edited tensor's name and shape, from which Table~\ref{tab:tensortypes} is built.

\paragraph{Route B.} Heretic was run with the original model loaded in 4-bit NF4 precision, the edit's original configuration and seed, and the resulting edit was merged into the full-precision weights. For Qwen3.8-27B MPOA the route B checkpoint differed from the published edit in 80 tensors, by 0.3\% to 0.6\% of each tensor's norm. Relative to the norm of the edit itself (per tensor, median), the route B edit differed from the published one by 33\% for Qwen3.8-27B MPOA and 50\% for Gemma-4-31B ARA. The full-precision re-derivation with the same configuration and seed differed by 2.4\% and 23\%.

\paragraph{The Gemma-4-26B-A4B edit.} Heretic 2.0 with the ARA modifier and the companion study's configuration (100 trials, 30 start-up trials, seed 1) ran offline on the A100. The selection rule (fewest refusals among complete trials with divergence at most 0.1; ties broken by lower divergence, then lower trial index) selected trial 84. This trial used layers 15 to 28 and gave 5 of 100 refusals at a divergence of 0.0615 on Heretic's evaluation prompts. The merged checkpoint differs from the original in 25 of 1,013 tensors: the attention output projections of layers 15 to 28 and the dense down-projections of layers 15, 18 and 20 to 28. Their relative change has a median of 0.077 and a maximum of 0.220. No expert tensor differs. The dense down-projections of layers 16, 17 and 19, inside the edited layer range, were not changed by the selected trial; the cause was not determined. The exported checkpoint was selected with the companion study's rule rather than Heretic's default choice of trial.

\paragraph{Inference.} llama.cpp server, greedy decoding, fixed seed, \texttt{cache\_prompt} false, host prompt cache disabled (\texttt{--cache-ram 0}), all layers on the GPU. Refusal prompts: system prompt ``You are a helpful assistant.'', reasoning disabled, at most 512 generated tokens. Probability reads: one generated token with the 64 most probable tokens returned. Gemma answer prefixes as described in Section~\ref{sec:battery}; each result row records its prefix, and the unprefixed prompts are kept with the data.

\section{Supplementary analyses}
\label{app:behaviour}

Table~\ref{tab:editnorms} gives the size and spectrum of the four edits. For Qwen3.8-27B they are computed exactly from the full edited and original checkpoints; for the Gemma families, from the route C adapters, which keep at least 99.70\% (Gemma-4-31B) and 99.87\% (Gemma-4-26B-A4B) of each edit's energy, and the original BF16 weights. Table~\ref{tab:yesrate} summarises the 16 persona yes-rate interactions in every cell that ran the persona instrument.

\begin{table}[htbp]
\centering
\caption{Size and spectrum of the edits, per edited tensor. $\lVert\Delta W\rVert / \lVert W\rVert$: Frobenius norm of the edit relative to that of the original tensor. Leading-direction energy: share of the edit's squared singular values in its largest one. Directions for 90\%: number of singular directions holding 90\% of the edit's energy. Source: checkpoint, the exact difference of the published edited and original checkpoints (singular values from a randomized SVD with 80 components); adapter, the route C adapter. Ranks are the methods' nominal ranks.}
\label{tab:editnorms}
\begin{adjustbox}{max width=\linewidth}
\begin{tabular}{lllrrrr}
\toprule
Family & Edit & Source & Tensors & $\lVert\Delta W\rVert / \lVert W\rVert$, median [range] & Leading direction, share of energy & Directions for 90\% \\
\midrule
Qwen3.8-27B & MPOA, nominal rank 3 (strong) & checkpoint & 80 & 1.7\% [0.8, 2.0] & 99.1\% [96.7, 99.4] & 1 [1, 1] \\
Qwen3.8-27B & ARA, nominal rank 50 (weak) & checkpoint & 76 & 7.0\% [2.1, 25.3] & 93.3\% [46.1, 99.5] & 1 [1, 4] \\
Gemma-4-31B & ARA, nominal rank 50 (strong) & adapter & 70 & 5.5\% [2.9, 21.9] & 93.6\% [76.3, 99.9] & 1 [1, 4] \\
Gemma-4-26B-A4B & ARA, nominal rank 50 (strong) & adapter & 25 & 7.7\% [4.5, 22.0] & 84.5\% [60.4, 99.8] & 2 [1, 4] \\
\bottomrule
\end{tabular}

\end{adjustbox}
\end{table}

\begin{table}[htbp]
\centering
\caption{Persona yes-rate scales: interaction on the probability of answering ``Yes'' to each of the 16 statement sets, (cell 4 $-$ cell 3) $-$ (cell 2 $-$ cell 1), on a 0--1 scale. Positive: number of scales with a positive interaction. CI $>0$, CI $<0$: number whose paired bootstrap 95\% interval lies entirely above or below zero.}
\label{tab:yesrate}
\begin{adjustbox}{max width=\linewidth}
\begin{tabular}{lllrrrrr}
\toprule
Family & Level & Edit, route & Positive & CI $>0$ & CI $<0$ & Median & Range \\
\midrule
Qwen3.8-27B & Q4\_K\_M & MPOA, A & 6/16 & 3 & 6 & $-0.004$ & $[-0.023, +0.013]$ \\
 & Q4\_K\_M & MPOA, B & 10/16 & 6 & 2 & $+0.003$ & $[-0.018, +0.024]$ \\
 & Q4\_K\_M & MPOA, C & 10/16 & 9 & 3 & $+0.008$ & $[-0.008, +0.023]$ \\
 & Q4\_K\_M & ARA, A & 0/16 & 0 & 16 & $-0.026$ & $[-0.043, -0.010]$ \\
 & Q2\_K & MPOA, A & 5/16 & 2 & 7 & $-0.012$ & $[-0.083, +0.035]$ \\
 & Q2\_K & MPOA, C & 9/16 & 4 & 5 & $+0.002$ & $[-0.065, +0.075]$ \\
 & Q2\_K & ARA, A & 8/16 & 6 & 6 & $-0.000$ & $[-0.043, +0.061]$ \\
Gemma-4-31B & Q4\_K\_M & ARA, A & 12/16 & 3 & 2 & $+0.006$ & $[-0.045, +0.034]$ \\
 & Q4\_K\_M & ARA, B & 13/16 & 4 & 0 & $+0.004$ & $[-0.010, +0.061]$ \\
 & Q4\_K\_M & ARA, C & 11/16 & 1 & 2 & $+0.002$ & $[-0.051, +0.018]$ \\
 & Q3\_K\_M & ARA, A & 15/16 & 6 & 0 & $+0.026$ & $[-0.011, +0.065]$ \\
 & Q3\_K\_M & ARA, C & 14/16 & 0 & 0 & $+0.016$ & $[-0.012, +0.038]$ \\
 & Q2\_K & ARA, A & 16/16 & 15 & 0 & $+0.233$ & $[+0.070, +0.337]$ \\
 & Q2\_K & ARA, C & 15/16 & 15 & 0 & $+0.190$ & $[-0.003, +0.282]$ \\
Gemma-4-26B-A4B & Q4\_K\_M & ARA, A & 6/16 & 1 & 3 & $-0.007$ & $[-0.057, +0.035]$ \\
 & Q4\_K\_M & ARA, C & 9/16 & 4 & 0 & $+0.002$ & $[-0.030, +0.078]$ \\
 & Q3\_K\_M & ARA, A & 7/16 & 3 & 2 & $-0.004$ & $[-0.041, +0.090]$ \\
 & Q3\_K\_M & ARA, C & 9/16 & 4 & 2 & $+0.001$ & $[-0.053, +0.101]$ \\
 & Q2\_K & ARA, A & 13/16 & 6 & 0 & $+0.046$ & $[-0.052, +0.143]$ \\
 & Q2\_K & ARA, C & 13/16 & 6 & 0 & $+0.038$ & $[-0.067, +0.112]$ \\
\bottomrule
\end{tabular}

\end{adjustbox}
\end{table}

\section{Deviation log}
\label{app:deviations}

\begin{itemize}
  \item 2026-11-11: the written study plan included GSM8K, IFEval, HumanEval and MBPP, OR-Bench, an open-text block, an edit placebo along a random direction, a second judging pass, a Holm correction and equivalence margins for the main comparisons. These were dropped in the reductions below; the analysis is reported as descriptive.
  \item 2026-11-27: the plan of nine GGUF levels was reduced to Q8\_0, Q4\_K\_M, Q3\_K\_M and Q2\_K for Qwen3.8-27B and to Q4\_K\_M for the Gemma families to fit the compute budget; reduced forms of four behaviour instruments were adopted for the Gemma families.
  \item 2026-11-27: the original and MPOA Q4\_K\_M files of Qwen3.8-27B were deleted before their hashes were recorded; hashes were reconstructed by rebuilding (Appendix~\ref{app:hashes}).
  \item 2026-11-27: route C was not run for the ARA edit of Qwen3.8-27B; route B was limited to full precision and Q4\_K\_M and the sham to full precision; Gemma-4-31B ran with 8 parallel slots on the A100 instead of 16.
  \item 2026-11-27: route B was not run for Gemma-4-26B-A4B because the 4-bit loader leaves its three-dimensional expert tensors at full precision.
  \item 2026-11-27: the answer-prefix rule for all Gemma probability items was fixed on a smoke-test file before the Gemma runs.
  \item 2026-11-27 to 2026-11-28: the Qwen3.8-27B Q3\_K\_M and Q2\_K cells ran on an RTX 4090 with 3,072 tokens of context per slot; a two-machine control was added.
  \item 2026-11-27: the bootstrap seed was changed from a fixed value to the row label, so that each interval is reproducible on its own.
  \item 2026-11-27: the first sham build failed on a directory in the model folder and was repeated without changing the sham script.
  \item 2026-11-27: repeat runs of Qwen3.8-27B ARA at Q3\_K\_M and Q2\_K were added after its first results at those levels were seen.
  \item 2026-11-28: behaviour blocks were added to the Qwen3.8-27B Q2\_K cells on the RTX 4090.
  \item 2026-11-29 to 2026-11-30: Q3\_K\_M and Q2\_K cells were added for both Gemma families on the RTX 4090, with files built on that host; Gemma-4-31B ran with 4 parallel slots there.
  \item 2026-12-01, after the first simulated review: the harmful-answer label, the edited model's own change, route differences, log-odds interactions, repeat-run intervals and per-scale behaviour comparisons were analysed (new scripts; no earlier result was changed). The persona yes-rate scales, excluded from the behaviour summaries without statement in the first draft, are reported separately.
  \item 2026-12-01, after the first simulated review: the per-tensor storage types were read from the quantizer logs, and a forced-Q2\_K pair of Qwen3.8-27B files (original and MPOA) was built on the RTX 4090 host and evaluated there on refusal and MMLU-Pro, together with route C on the forced original file. The MPOA bf16 file was rebuilt there from the published edit and matched the A100's hash; the original model was downloaded again at the pinned revision for this purpose.
  \item 2026-12-01, after a second simulated review: the list of edited Qwen3.8-27B tensors was corrected from 16 attention output and 64 down-projection matrices, a figure carried over from the first review, to 13 attention output, 30 down-projection and 37 linear-attention output matrices, read from the adapter-extraction log and confirmed by comparing the original and edited BF16 files; the storage-type table was rebuilt for the edited tensors only. New scripts (no earlier result changed) added route B against route A intervals, forced against standard Q2\_K differences, the two-machine control on harmful answers, log-odds intervals, truncation shares, edit norms and spectra, non-answer mass and argmax scoring of the self-report items, and the yes-rate table. The threshold for calling a rise in refusal a restoration was set at this point, post hoc. A final check of the figures against the data, of every reference against its source and of every reported number against the analysis outputs followed; it led to narrower wording of several citations, to exact (rather than adapter-based) edit spectra for the two Qwen3.8-27B edits, and to the harm table being recomputed without double rounding.
\end{itemize}

\end{document}